\let\BasketKernelLabel\label
\documentclass[10pt,prd,aps,superscriptaddress,floatfix,nofootinbib,eqsecnum]{revtex4-2}
\let\label\BasketKernelLabel
\pdfoutput=1

\usepackage[utf8]{inputenc}
\usepackage{amsfonts}
\usepackage{amsmath}
\usepackage{amssymb}
\usepackage{bm}
\usepackage{dcolumn}
\usepackage{graphicx}
\usepackage[caption=false,font=small]{subfig}
\usepackage[english]{babel}
\usepackage{multirow}

\usepackage[T1]{fontenc}

\usepackage[caption=false,font=small]{subfig}
\usepackage{booktabs,array}
\usepackage{xcolor}
\usepackage[colorlinks,citecolor=blue,urlcolor=blue,linkcolor=blue]{hyperref}

\newcommand{\dd}{\mathrm d}
\newcommand{\ii}{\mathrm i}
\newcommand{\ee}{\mathrm e}
\newcommand{\order}{\mathcal O}
\newcommand{\bb}{\mathcal B}
\newcommand{\sumint}{\mathop{\sum\!\!\!\!\!\!\!\int}}
\newcommand{\epsab}{\varepsilon}
\newcommand{\appref}[1]{Appendix~\ref{#1}}

\begin{document}

\title{Thermal basketball diagram for a charged scalar field at finite chemical potential}

\author{Matheus C. Ferreira}\email{matheuscuradoferreira@gmail.com}
\affiliation{Centro Brasileiro de Pesquisas F\'{\i}sicas,
Rua Dr. Xavier Sigaud 150,
22290-180 Rio de Janeiro, RJ, Brazil}

\author{Lucas G. Câmara} \email{Lgondimcamara@gmail.com}
\affiliation{Departamento de F\'{\i}sica Te\'orica, Universidade do Estado do Rio de Janeiro, 20550-013 Rio de Janeiro, RJ, Brazil}

\author{Rudnei O. Ramos}
\email{rudnei@uerj.br}
\affiliation{Departamento de F\'{\i}sica Te\'orica, Universidade do Estado do Rio de Janeiro, 20550-013 Rio de Janeiro, RJ, Brazil}

\begin{abstract}
We evaluate the three-loop basketball diagram for a complex scalar field of mass $m$ and quartic coupling $\lambda$ at temperature $T$ and chemical potential $|\mu|<m$. Charge conservation at each vertex correlates the particle and antiparticle occupations when two or more internal lines are placed on shell. We separate the vacuum subgraphs from the finite thermal kernels and recover the known neutral integral at $\mu=0$. We obtain the leading dilute-gas behavior of each thermal sector. At high temperature and fixed $\mu/m$, we derive analytic mass-dependent corrections to both the two- and three-thermal-line kernels through first order in $m/T$, including the logarithmic terms. We then combine the computation of the basketball diagram with the remaining connected diagrams and vacuum counterterms to obtain the vacuum-subtracted pressure and charge susceptibility through order $\lambda^2$ and illustrate their chemical potential 
dependence in the normal phase. We show that the susceptibility is particularly sensitive to the breakdown of the fixed-order expansion near the thermal screening scale.

\end{abstract}

\maketitle

\section{Introduction}
\label{sec:introduction}

For a massive scalar gas, the first correction to the ideal-gas pressure from a quartic interaction is determined by a thermal tadpole. 
At second order in the coupling, the pressure also depends on the three-loop basketball diagram, in which four propagators connect 
two quartic vertices. Andersen, Braaten and Strickland (ABS)~\cite{Andersen:2000zn} evaluated this three-loop integral for 
a real scalar field and obtained the pressure through order $\lambda^2$ for arbitrary mass-to-temperature ratio $m/T$. 
Retaining the mass gives access to both the dilute gas and the relativistic regime. It also makes the integral useful in screened 
perturbation theory~\cite{Andersen:2000yj}, where the propagators carry a thermal mass even if the vacuum theory is massless.

A complex scalar field admits a conserved charge, and its pressure as a function of temperature and chemical potential, $P(T,\mu)$, 
describes how the gas responds to a charge imbalance. The first derivative with respect to the chemical potential gives the 
net density $n_Q$, while the second gives the charge susceptibility $\chi_Q$, which provides a measure of equilibrium charge fluctuations. 
At $\mu=0$ charge conjugation forces $n_Q$ to vanish, but the fluctuations remain finite at nonzero temperature. Computing 
them requires knowing how the pressure varies in a neighborhood of $\mu=0$. For the order-$\lambda^2$ basketball contribution, 
this dependence is especially instructive. A single on-shell line samples the average of the particle and antiparticle 
occupations. With two or more lines on shell, charge conservation at each vertex fixes which products of occupations occur. 
Terms quadratic in the difference of the two occupations contribute to $\chi_Q$ even at $\mu=0$.

We extend the thermal decomposition of the basketball diagram~\cite{Andersen:2000zn,Bugrii:1995vn} to a 
nonzero chemical potential, using the mixed representation of thermal 
propagators~\cite{Espinosa:2005gq,Brandt:2005vc,Brandt:2006bv,Das:2006cg} to keep track of charge flow. 
We combine the resulting finite thermal kernels with the other connected vacuum diagrams and counterterms  
to obtain the vacuum-subtracted pressure and its charge susceptibility through order $\lambda^2$. Keeping the full 
dependence on $m/T$ and $\mu/m$ allows us to compare successive orders in both observables. This comparison matters 
at high temperature, where the free static mode has squared mass $m^2-\mu^2$. Differentiation with respect to $\mu$ 
enhances the sensitivity to this soft scale, so the susceptibility can reveal a loss of perturbative accuracy while the 
two pressure curves are still close.

A further motivation comes from Bose--Einstein condensation at fixed charge. In the one-loop effective-potential analysis 
of Benson, Bernstein and Dodelson~\cite{Benson:1991nj}, the charge constraint relates the chemical potential to 
the density as the gas approaches condensation. Our equation of state supplies the higher-order relation 
$n_Q=(\partial P/\partial\mu)_T$ on the normal side, where $|\mu|<m$ and the weak-coupling expansion is controlled. 
It thus provides a weak-coupling benchmark for lattice calculations of the charged gas~\cite{Gattringer:2012df} 
and for self-consistent treatments of condensation~\cite{Marko:2014hea}. At low temperature, the gap $m-|\mu|$ 
controls the thermal population of the lighter charge sector. At zero temperature, the pressure therefore 
becomes independent of $\mu$ below onset, as required by the Silver Blaze property~\cite{Marko:2014hea}. 
Determining the phase boundary itself would require the dependence of the grand potential on the condensate.

The thermodynamics of interacting Bose gases at finite chemical
potential is relevant to a variety of problems in cosmology,
astrophysics, and strongly interacting matter. In cosmological
models of asymmetric bosonic dark matter, a conserved charge
allows for an imbalance between particle and antiparticle
populations. The associated chemical potential enters the
equilibrium distributions and determines, together with the
temperature and the interactions, the thermodynamic properties
of the gas. These properties are relevant to the thermal history
of the dark sector and to the conditions under which a
Bose--Einstein condensate may form in the early
Universe~\cite{Briscese:2011,Aguirre:2016,HajiSadeghi:2017}.

In dense stellar matter, charged bosonic excitations can also
contribute to the equation of state. In proto-neutron stars,
for instance, thermal kaons can populate the medium well
before the onset of condensation, affecting its composition
and thermodynamic properties~\cite{Pons:2000,Banik:2012}.
Such contributions have also been incorporated into equations
of state developed for simulations of core-collapse supernovae
and neutron star mergers~\cite{Malik:2021}. Another example
arises in QCD at finite isospin chemical potential, where
charged pions play a central role in the low-energy dynamics
and the equation of state can be investigated using lattice
simulations~\cite{Son:2001,Brandt:2023}. Although the microscopic
interactions differ among these systems, a complex scalar
field with a quartic self-interaction provides a simple
framework for investigating the interplay between thermal
fluctuations, interactions, and a conserved charge.

This work is organized as follows.
Sections~\ref{sec:setup} and~\ref{sec:mixedcuts} establish the charge routing and decompose the basketball according to the number of thermal lines. Section~\ref{sec:cutsectors} gives the radial kernels, and Secs.~\ref{sec:hight} and~\ref{sec:lowt} examine their high- and low-temperature limits. Section~\ref{sec:finalchecks} assembles the full diagram. Section~\ref{sec:pressure} applies the result to the pressure and charge susceptibility, and Sec.~\ref{sec:conclusions} discusses the implications. The appendices provide details of the calculations, including the contraction counting, the thermal-cut decomposition, the vacuum and radial integrals, the numerical procedure, the asymptotic expansions, and the pressure renormalization.

\section{Charged propagators and the basketball diagram}
\label{sec:setup}

We begin by specifying the scalar theory and our conventions for its grand potential at finite temperature and 
chemical potential. The two real components of the complex scalar field make the $O(2)$ symmetry explicit, 
while the charge basis identifies the charge carried by each line at a vertex. We use both 
descriptions to fix the normalization of the basketball diagram and to identify the three-loop integral to be evaluated.

\subsection{Euclidean \texorpdfstring{$O(2)$}{O(2)} model at finite chemical potential}
\label{sec:model}

We write the complex field as
\begin{equation}
\phi=\frac{\phi_1+\ii\phi_2}{\sqrt2},
\end{equation}
and collect its real components in the doublet $\Phi=(\phi_1,\phi_2)$. Repeated $O(2)$ indices $a,b=1,2$ are summed. We use dimensional regularization in $d=4-2\epsilon$ Euclidean space-time dimensions. We write $\beta=1/T$ and $X=(\tau,\mathbf x)$, with periodic boundary conditions in imaginary time, $0\leq\tau<\beta$. Our integration convention is
\begin{equation}
\int_X\equiv\int_0^\beta\!\dd\tau\int\!\dd^{d-1} x,
\qquad
\int_{X,Y}\equiv\int_X\int_Y.
\label{eq:coordinate-measure}
\end{equation}
The grand-potential density is $\mathcal F=-(T/V)\ln Z=-P$, with $Z$ the grand canonical partition function. We expand about the symmetric state. Both excitation energies are positive for $|\mu|<m$, where $m$ denotes the mass in the free propagator.

The Euclidean action in the symmetric phase is
\begin{align}
S=&S_0+S_{\rm int},\nonumber\\
S_0=&\frac12\int_X\left[(\partial_\tau\phi_1-\ii\mu\phi_2)^2
+(\partial_\tau\phi_2+\ii\mu\phi_1)^2
+(\nabla\phi_1)^2+(\nabla\phi_2)^2+m^2(\phi_1^2+\phi_2^2)\right],
\label{eq:SE0}\\
S_{\rm int}=&\frac{\lambda}{4!}\int_X(\Phi_a\Phi_a)^2
=\frac{\lambda}{24}\int_X (\phi_1^2+\phi_2^2)^2.
\label{eq:Sint}
\end{align}

For any internal bosonic line $i$ we write the space-time momentum as
\begin{equation}
K_i=(\omega_{n_i},\mathbf k_i),\qquad
E_i=\sqrt{k_i^2+m^2},\qquad
\omega_{n_i}=2\pi n_iT,\qquad k_i=|\mathbf k_i|,
\label{eq:momentum-def}
\end{equation}
where $n_i\in\mathbb Z$ labels the bosonic Matsubara frequency.
We use the Fourier phase $\exp[\ii(\omega_n\tau+\mathbf k\cdot\mathbf x)]$, so that $\partial_\tau\to\ii\omega_n$.
For vacuum subgraphs we use the integration measure
\begin{equation}
\int_{K_i}\equiv\left(\frac{\ee^{\gamma_E}\overline M^2}{4\pi}\right)^\epsilon
\int\frac{\dd^d K_i}{(2\pi)^d},
\qquad
\int_{Q_i,R_j}\equiv\int_{Q_i}\int_{R_j}.
\label{eq:vacmeasure}
\end{equation}
Here $\gamma_E$ is the Euler--Mascheroni constant and $\overline M$ is the scale of modified minimal subtraction ($\overline{\rm MS}$). At finite temperature the corresponding sum-integral is
\begin{equation}
\int_{K_i} \to \sumint_{K_i}\equiv T\sum_{n_i\in\mathbb Z}\int_{\mathbf k_i}, \qquad \int_{\mathbf k_i}\equiv
\left(\frac{\ee^{\gamma_E}\overline M^2}{4\pi}\right)^\epsilon
\int\frac{\dd^{d-1} k_i}{(2\pi)^{d-1}}.
\label{eq:sumint}
\end{equation}

The inverse propagator following from Eq.~\eqref{eq:SE0} is
\begin{equation}
\mathcal G_0^{-1}(K_i)=
\begin{pmatrix}
A_i&-B_i\\[2pt]
B_i&A_i
\end{pmatrix},\qquad
A_i=\omega_{n_i}^2+E_i^2-\mu^2,\qquad B_i=2\mu\omega_{n_i}.
\label{eq:inverse-matrix}
\end{equation}
Its inverse is
\begin{equation}
\mathcal G_0(K_i)=\frac{1}{A_i^2+B_i^2}
\begin{pmatrix}
A_i&B_i\\[2pt]
-B_i&A_i
\end{pmatrix}.
\label{eq:fullmatrix}
\end{equation}
It is convenient to define 
\begin{equation}
G_{\rm d}(K_i)=\frac{A_i}{A_i^2+B_i^2},\qquad
G_{\rm a}(K_i)=\frac{B_i}{A_i^2+B_i^2},\qquad
\epsab=\begin{pmatrix}0&1\\-1&0\end{pmatrix},
\label{eq:daskew}
\end{equation}
so that the propagator is $\mathcal G_0=G_{\rm d}\mathbf 1+G_{\rm a}\epsab$, 
where $\mathbf1$ is the $2\times2$ identity matrix. The antisymmetric component satisfies
\begin{equation}
G_{\rm a}(-\omega_{n_i},\mathbf k_i)=-G_{\rm a}(\omega_{n_i},\mathbf k_i).
\label{eq:odd}
\end{equation}
The same off-diagonal structure, with entries proportional to the chemical potential and the Matsubara frequency, 
appears in finite-density $O(2)$ treatments such as Refs.~\cite{Andersen:2008tn,Marko:2014hea}.

\subsection{Charge basis and flow}
\label{sec:diag}

At finite chemical potential $\mu$, we define the scalar propagator as
\begin{equation}
D_c(K_i)=\frac{1}{(\omega_{n_i}+\ii c\mu)^2+E_i^2}, \qquad c=\pm1.
\label{eq:Dc}
\end{equation}
Then
\begin{equation}
A_i^2+B_i^2=D_+^{-1}(K_i)D_-^{-1}(K_i),\qquad
D_c(-K_i)=D_{-c}(K_i),
\label{eq:reversal}
\end{equation}
where $-K_i\equiv(-\omega_{n_i},-\mathbf k_i)$. Thus
\begin{equation}
G_{\rm d}=\frac{D_++D_-}{2},\qquad
G_{\rm a}=\frac{\ii}{2}(D_+-D_-),
\label{eq:basisrelation}
\end{equation}
and hence
\begin{equation}
G_{\rm d}(K_i)^2+G_{\rm a}(K_i)^2=D_+(K_i)D_-(K_i)=\det\mathcal G_0(K_i).
\label{eq:detrelation}
\end{equation}

\subsection{The basketball diagram}
\label{sec:contraction}

The basketball diagram enters the connected expansion of $\ln Z$ at second order in the interaction. 
Its contribution to the grand-potential density is
\begin{equation}
\mathcal F_{\rm B}
=-\frac{T}{V}\frac12\left(\frac{\lambda}{4!}\right)^2
\int_{X,Y}\left\langle (\Phi_a\Phi_a)^2_X(\Phi_b\Phi_b)^2_Y\right\rangle_{0,{\rm conn}}^{\rm B}.
\label{eq:logZ}
\end{equation}
The Gaussian expectation value is taken with $S_0$. The superscript B restricts the sum to contractions in which all four lines join $X$ to $Y$.

Directly summing the $4!$ cross-vertex Wick pairings and the two $O(2)$ field components gives
\begin{equation}
\left\langle (\Phi_a\Phi_a)^2_X(\Phi_b\Phi_b)^2_Y\right\rangle_{0,{\rm conn}}^{\rm B}
=64\left[G_{\rm d}(X-Y)^2+G_{\rm a}(X-Y)^2\right]^2.
\label{eq:wicksum}
\end{equation}
\ref{app:index} enumerates the cross-vertex Wick contractions.  Inserting Eq.~\eqref{eq:wicksum} into 
Eq.~\eqref{eq:logZ} and using translation invariance yields
\begin{equation}
\mathcal F_{\rm B}
=-\frac{\lambda^2}{18}\,\bb(T,\mu;m),
\qquad
\bb\equiv\int_X\left[G_{\rm d}(X)^2+G_{\rm a}(X)^2\right]^2.
\label{eq:master}
\end{equation}
The linear relation $D_\pm=G_{\rm d}\mp\ii G_{\rm a}$ also holds in coordinate space. Multiplication at the same separation $X$ gives
\begin{equation}
\bb(T,\mu;m)=\int_X D_+(X)^2D_-(X)^2.
\label{eq:coordcharged}
\end{equation}
The role of the off-diagonal propagator is explicit in the expansion
\begin{equation}
\left(G_{\rm d}^2+G_{\rm a}^2\right)^2
=G_{\rm d}^4+2G_{\rm d}^2G_{\rm a}^2+G_{\rm a}^4.
\label{eq:missingterms}
\end{equation}
The oddness of $G_{\rm a}$ in Matsubara frequency removes it from a tadpole sum. In the basketball diagram it enters in even powers, as Eq.~\eqref{eq:missingterms} shows.

\begin{figure}[ht]
\centering
\includegraphics[width=74mm]{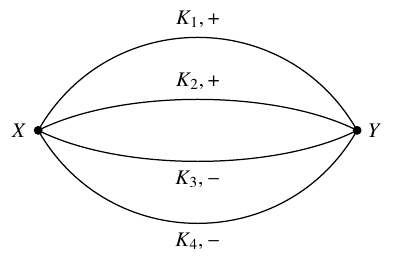}
\caption{One charge routing of the basketball diagram. Each line is labeled by its momentum and charge. Reversing all four charges gives the conjugate routing.}
\label{fig:charge-routing}
\end{figure}

We now use the four line momenta introduced in Eq.~\eqref{eq:momentum-def}, with $K_4=-K_1-K_2-K_3$. Fourier transforming Eq.~\eqref{eq:coordcharged} gives
\begin{equation}
\bb=\sumint_{K_1,K_2,K_3}
D_+(K_1)D_+(K_2)D_-(K_3)D_-(K_4).
\label{eq:safe}
\end{equation}
Charge conjugation interchanges the two propagators, $+\leftrightarrow-$. 
Since the two orientations are related by reversing all loop momenta, the grand-potential contribution can be written in the manifestly charge-even form
\begin{equation}
\begin{aligned}
\mathcal F_{\rm B}=-\frac{\lambda^2}{36}\sumint_{K_1,K_2,K_3}\!\Big[&
D_+(K_1)D_+(K_2)D_-(K_3)D_-(K_4)\\
&+D_-(K_1)D_-(K_2)D_+(K_3)D_+(K_4)\Big].
\end{aligned}
\label{eq:charged-basketball-corrected}
\end{equation}
Each line carries a shift fixed by its own charge, including the fourth line whose Matsubara frequency is fixed by momentum conservation.
The corresponding routing is shown in Fig.~\ref{fig:charge-routing}.

At $\mu=0$, $D_+=D_-$ and Eq.~\eqref{eq:safe} becomes the massive neutral basketball of ABS. The prefactor in Eq.~\eqref{eq:master} is the $O(2)$ factor. For a single real field with interaction $\lambda\phi^4/4!$ the corresponding factor is $-\lambda^2/48$. Independently, in the complex basis $S_{\rm int}=(\lambda/6)\int_X(\phi^*\phi)^2$ and there are $2!2!$ cross-vertex contractions, giving $-(\lambda/6)^2\,2!2!/2=-\lambda^2/18$.

\section{Mixed representation and thermal cuts}
\label{sec:mixedcuts}

The charge routing fixes which four propagators enter the diagram. To separate its vacuum part from 
the contribution of particles and antiparticles in the bath, we retain the spatial momenta and 
transform the Matsubara frequencies to imaginary time. The integral over the time separating 
the two vertices then organizes the result by the number of thermal occupation factors.

\subsection{Propagators in imaginary time}
\label{sec:mixed}

For $0<\tau<\beta$ the two propagators are~\cite{Brandt:2006bv,Das:2006cg}
\begin{align}
\Delta_+(\tau,E)&=\frac{\ee^{-\mu\tau}}{2E}
\left[(1+n_B(E+\mu))\ee^{-E\tau}+n_B(E-\mu)\ee^{E\tau}\right],\label{eq:mixedplus}\\
\Delta_-(\tau,E)&=\frac{\ee^{+\mu\tau}}{2E}
\left[(1+n_B(E-\mu))\ee^{-E\tau}+n_B(E+\mu)\ee^{E\tau}\right],\label{eq:mixedminus}
\end{align}
where $n_B$ is the Bose--Einstein distribution
\begin{equation}
n_B(x)=\frac{1}{\ee^{\beta x}-1}.
\label{eq:bose-distribution}
\end{equation}
For $K=(\omega_n,\mathbf k)$ and $E=\sqrt{k^2+m^2}$, the propagators in Eqs.~\eqref{eq:mixedplus} and \eqref{eq:mixedminus} 
are normalized so that
\begin{equation}
D_c(K)=\int_0^\beta\!\dd\tau\,\ee^{\ii\omega_n\tau}\Delta_c(\tau,E).
\end{equation}
With this phase convention the mixed propagator evaluates the coordinate-space propagator at 
reversed time relative to Sec.~\ref{sec:model}. Periodicity makes this common reversal immaterial under the vertex-time integral.

Using $\mathbf k_4=-\mathbf k_1-\mathbf k_2-\mathbf k_3$ and the spatial measure defined in 
Eq.~\eqref{eq:sumint}, Eq.~\eqref{eq:coordcharged} becomes
\begin{equation}
\bb=\int_0^\beta\!\dd\tau
\int_{\mathbf k_1}\int_{\mathbf k_2}\int_{\mathbf k_3}
\Delta_+(\tau,E_1)\Delta_+(\tau,E_2)
\Delta_-(\tau,E_3)\Delta_-(\tau,E_4).
\label{eq:mixedbasket}
\end{equation}
Because the four charges are $(+,+,-,-)$, the explicit factors $\exp(\mp\mu\tau)$ cancel exactly. 
The chemical potential therefore remains only in the Bose--Einstein weights.

For a line of charge $c=\pm1$ and a sign $\sigma=\pm1$, we define the compact mixed-representation weight
\begin{equation}
w_c(\sigma;E)=\delta_{\sigma,-1}+n_B(E-\sigma c\mu),
\label{eq:wdef}
\end{equation}
where $\delta_{\sigma,-1}$ is a Kronecker delta. For the routing $(c_1,c_2,c_3,c_4)=(+1,+1,-1,-1)$ the individual propagators read
\begin{equation}
    \Delta_{c} (\tau, E) = \frac{e^{-c\mu \tau}}{2E} \sum_{\sigma = \pm 1} w_c(\sigma;E) e^{\sigma E \tau}.
\end{equation}

Performing the $\tau$ integral gives
\begin{equation}
\begin{aligned}
\bb=&\int_{\mathbf k_1}\int_{\mathbf k_2}\int_{\mathbf k_3}
\frac{1}{16E_1E_2E_3E_4}
\sum_{\sigma_1,\sigma_2,\sigma_3,\sigma_4=\pm1}
\left[\prod_{i=1}^4w_{c_i}(\sigma_i;E_i)\right]
\frac{\ee^{\beta\mathcal E_{\boldsymbol\sigma}}-1}
{\mathcal E_{\boldsymbol\sigma}},
\\
\mathcal E_{\boldsymbol\sigma} &=\sum_{i=1}^4\sigma_iE_i.
\end{aligned}
\label{eq:exact16}
\end{equation}
The time integral equals $\beta$ at $\mathcal E_{\boldsymbol\sigma}=0$. All occupation numbers have positive arguments throughout the domain $|\mu|<m$.

\subsection{Expansion in occupation numbers}
\label{sec:cut}

The Bose identity $1+n_B(x)=\ee^{\beta x}n_B(x)$ implies
\begin{equation}
\ee^{\beta(\sigma E-c\mu)}w_c(\sigma;E)=w_{-c}(-\sigma;E),
\label{eq:KMS}
\end{equation}
which is the Kubo--Martin--Schwinger (KMS) relation for a line of charge $c$ at finite chemical potential.
Multiplying Eq.~\eqref{eq:KMS} for the four internal lines of the basketball diagram and using $\sum_i c_i=0$ shows that the numerator of Eq.~\eqref{eq:exact16} can be expanded in terms containing zero, one, two, or three Bose--Einstein factors. The term with four Bose--Einstein factors cancels identically between the two KMS-related products. At a zero of $\mathcal E_{\boldsymbol\sigma}$ the complete numerator vanishes by the same identity. Thus, replacing the common inverse energy by $(\mathcal E_{\boldsymbol\sigma}\pm\ii0)^{-1}$ gives a vanishing coefficient for the Dirac delta distribution in the full sum. Individual terms of a cut decomposition can still carry discontinuities.
Grouping the surviving terms by the number of Bose factors gives
\begin{equation}
\bb=\bb_0+\bb_1+\bb_2+\bb_3.
\label{eq:cutdecomp}
\end{equation}
This is the charged counterpart of the neutral thermal decomposition~\cite{Andersen:2000zn,Bugrii:1995vn}. The individual two- and three-thermal terms inherit the symmetric principal value at a vanishing energy denominator. Their sum is regular there, as follows from the original time integral and the identity in \appref{app:mixed_derivation}.

\section{Thermal-cut sectors}
\label{sec:cutsectors}

The thermal decomposition allows us to identify the vacuum amplitudes that accompany each set of on-shell lines. A single thermal line probes the vacuum self-energy on its mass shell, while a pair probes a vacuum bubble whose external momentum depends on the relative orientation of the two lines. We use these observations to isolate the ultraviolet poles and express the remaining charge dependence in integrals suitable for numerical evaluation.

\subsection{The vacuum term and the Silver Blaze property}\label{sec:zeroone}

For $|\mu|<m$, the zero-temperature energy contours can be shifted without crossing poles. Hence
\begin{equation}
\bb_0(T,\mu;m)=\bb_0(0,0;m).
\label{eq:silver}
\end{equation}
This is the Silver Blaze property for the grand potential~\cite{Marko:2014hea}. At zero temperature it is independent of $\mu$ as long as $|\mu|$ remains below the mass threshold. The coordinate-space calculation of ABS gives
\begin{equation}
\bb_0=
\frac{m^4}{(4\pi)^6}
\left(\frac{\overline M}{m}\right)^{6\epsilon}
\left[\frac{2}{\epsilon^3}+\frac{23}{3\epsilon^2}
+\frac{35+\pi^2}{2\epsilon}+C_0\right],
\label{eq:B0}
\end{equation}
where $\zeta(s)$ denotes the Riemann zeta function and
\begin{equation}
C_0=\frac{275}{12}+\frac{23}{2}\zeta(2)-2\zeta(3)\simeq39.429.
\label{eq:C0}
\end{equation}
The coordinate-space representation leading to Eq.~\eqref{eq:B0} is recalled in \appref{app:vacuum}.

\subsection{The on-shell vacuum sunset}\label{sec:one}

With one line on shell, the other three form a two-loop vacuum sunset. Its external momentum satisfies 
$P^2=-m^2$ for either energy sign. Each of the four choices of thermal line therefore gives the same contribution,
\begin{equation}
\bb_1=4I_{\mathrm{sun}}(-m^2)
\sum_{\sigma=\pm1}\int_{\mathbf k_1}
\frac{n_B(E_1-\sigma\mu)}{2E_1}.
\label{eq:B1factorized}
\end{equation}
Here the vacuum sunset integral is defined by
\begin{equation}
I_{\mathrm{sun}}(P^2)=\int_{Q,R}
\frac{1}
{(Q^2+m^2)(R^2+m^2)[(P+Q+R)^2+m^2]}.
\label{eq:sunsetdef}
\end{equation}

In the measure of Eq.~\eqref{eq:vacmeasure} the on-shell result is~\cite{Andersen:2000zn}
\begin{equation}
I_{\rm sun}(-m^2)=\frac{m^2}{(4\pi)^4}
\left(\frac{\overline M}{m}\right)^{4\epsilon}
\left[-\frac{3}{2\epsilon^2}-\frac{17}{4\epsilon}+C_1\right],
\; \; C_1=-\frac{59}{8}-\frac32\zeta(2)\simeq-9.8424.
\label{eq:sunset}
\end{equation}
The poles of the vacuum sunset require the thermal phase-space integral in $3-2\epsilon$ spatial dimensions. Writing $D=3-2\epsilon$, the solid angle is $2\pi^{D/2}/\Gamma(D/2)$. Including $1/(2E_1)$ and the measure in Eq.~\eqref{eq:sumint}, the radial prefactor is $\ee^{\gamma_E\epsilon}\overline M^{2\epsilon}/[8\pi^{3/2}\Gamma(3/2-\epsilon)]$ multiplying the integral of $k_1^{2-2\epsilon}[n_B(E_1-\mu)+n_B(E_1+\mu)]/E_1$.
In our integration measure the phase-space factor is
\begin{equation}
\sum_{\sigma=\pm1}\int_{\mathbf k_1}
\frac{n_B(E_1-\sigma\mu)}{2E_1}
=\frac{T^2}{(4\pi)^2}
\left(\frac{\overline M}{m}\right)^{2\epsilon}J_1^{\rm ch}.
\label{eq:J1phase}
\end{equation}
The dimensionless thermal function is
\begin{align}
J_1^{\rm ch} \equiv &\frac{2\ee^{\gamma_E\epsilon}\Gamma(1/2)}{\Gamma(3/2-\epsilon)}
\frac{m^{2\epsilon}}{T^2}
\int_0^\infty\!\dd k_1\,\frac{k_1^{2-2\epsilon}}{E_1}
\left[n_B(E_1-\mu)+n_B(E_1+\mu)\right],
\label{eq:J1eps}
\end{align}
As in ABS, the $\epsilon$ dependence of $J_1^{\rm ch}$ is implicit. It must be retained in products with ultraviolet poles.

At $\epsilon=0$, Eq.~\eqref{eq:J1eps} reduces to the three-dimensional expression
\begin{equation}
J_1^{\rm ch}\big|_{\epsilon=0}=\frac{4}{T^2}\int_0^\infty\!\dd k_1\,
\frac{k_1^2}{E_1}\left[n_B(E_1-\mu)+n_B(E_1+\mu)\right].
\label{eq:J1}
\end{equation}
Combining Eqs.~\eqref{eq:B1factorized}, \eqref{eq:J1phase}, and \eqref{eq:sunset} gives
\begin{equation}
\bb_1=
\frac{4m^2T^2}{(4\pi)^6}
\left(\frac{\overline M}{m}\right)^{6\epsilon}
\left[-\frac{3}{2\epsilon^2}-\frac{17}{4\epsilon}+C_1\right]J_1^{\rm ch}.
\label{eq:B1}
\end{equation}
All dependence on $\mu$ resides in the thermal phase space. The vacuum sunset is the same as in the neutral theory.

\subsection{The vacuum bubble and the kernels with two and three thermal lines}
\label{sec:twocut}

Putting two lines on shell leaves a vacuum bubble. Its real part depends on their signed energy sum and total spatial momentum. The momentum-independent ultraviolet pole factorizes into a product of one-line phase-space integrals. The finite remainder retains the charge labels of the two lines.
Let $K_2^{cd}$ denote the finite kernel for a pair of charges $c,d$, as defined in Eq.~\eqref{eq:K2cd}. Among the six pairs of the charge multiset $(+,+,-,-)$ there is one $++$ pair, one $--$ pair and four $+-$ pairs.  Hence,
\begin{equation}
K_2^{\rm ch}=\frac16\left(K_2^{++}+4K_2^{+-}+K_2^{--}\right).
\label{eq:K2avg}
\end{equation}
Summing Eq.~\eqref{eq:B2pair} over the six pairs gives
\begin{equation}
\bb_2=\frac{6T^4}{(4\pi)^6}
\left(\frac{\overline M}{m}\right)^{6\epsilon}
\left[\left(\frac1\epsilon+2\right)(J_1^{\rm ch})^2+K_2^{\rm ch}\right].
\label{eq:B2}
\end{equation}
The pole is common to all six pairs. The finite remainder retains the distinction between equal and opposite charges.

Putting three lines on shell leaves a single propagator. Its principal-value pole is integrable after averaging over the spatial directions. The four choices of uncut line give identical integrated contributions by charge conjugation and permutation symmetry,

\begin{equation}
\bb_3=\frac{4T^4}{(4\pi)^6}K_3^{\rm ch}.
\label{eq:B3}
\end{equation}
The explicit integral for $K_3^{\rm ch}$ is given in Eq.~\eqref{eq:rad3main}, with the angular reduction in \appref{app:radial}.

To evaluate these kernels, define $a_i=[n_B(E_i-\mu)+n_B(E_i+\mu)]/2$ and
$b_i=[n_B(E_i-\mu)-n_B(E_i+\mu)]/2$. Each line weight is $a_i+\sigma_i c_i b_i$. Averaging the charge placements in $(+,+,-,-)$ gives $\langle c_i\rangle=0$, $\langle c_i c_j\rangle=-1/3$ for distinct lines, and $\langle c_i c_j c_k\rangle=0$. Thus the weights for a pair and a triplet simplify to
\begin{align}
W_{12}&=a_1a_2-\tfrac13\sigma_1\sigma_2 b_1b_2,\\
W_{123}&=a_1a_2a_3-\tfrac13\sum_{\rm cyclic}
\sigma_1\sigma_2 b_1b_2a_3 .
\end{align}
These expressions make charge conjugation manifest, since $a_i$ is even and $b_i$ is odd in $\mu$. The second term in each expression measures precisely what is lost by independently averaging the occupations on each line.

In terms of these weights, both thermal functions have a single radial representation. In $K_2^{\rm ch}$, let $\kappa$ denote the magnitude of the sum of the two thermal momenta. Then
\begin{align}
K_2^{\rm ch}=&-\frac{8}{T^4}\int_0^\infty\!\dd k_1\,\frac{k_1}{E_1}
\int_0^\infty\!\dd k_2\,\frac{k_2}{E_2}
\sum_{\sigma_1,\sigma_2=\pm1} W_{12}
\int_{|k_1-k_2|}^{k_1+k_2}\!\dd\kappa\,\kappa\,
 f_2(\sigma_1 E_1+\sigma_2 E_2,\kappa),\label{eq:rad2main}\\
K_3^{\rm ch}=&\frac{48}{T^4}\int_{k_1>k_2>k_3>0}
\left(\prod_{i=1}^3\dd k_i\,\frac{k_i}{E_i}\right)
\sum_{\sigma_1,\sigma_2,\sigma_3=\pm1}
W_{123}\,\mathcal F_3\!\left(\sum_{i=1}^3\sigma_i E_i;k_1,k_2,k_3\right).
\label{eq:rad3main}
\end{align}
The angular functions $f_2$ and $\mathcal F_3$ are independent of $T$ and $\mu$ and are given in 
Eqs.~\eqref{eq:f2} and~\eqref{eq:F3}. The ordered integration domain in Eq.~\eqref{eq:rad3main} 
accounts for the factor of $3!$ relative to the full cube. All density dependence is explicit in the occupations.
At $\mu=0$ both kernels reduce to the corresponding ABS integrals~\cite{Andersen:2000zn}. 

\begin{table}[ht]
\centering
\caption{Dimensionless functions at $T=m$ and $\epsilon=0$. Parentheses give conservative estimates of the numerical uncertainty in the last digits, based on independent randomized integrations and comparison of the two parametrizations.}
\label{tab:kernels}
\begin{tabular}{rrrr}\toprule
$|\mu|/m$ & $J_1^{\rm ch}$ & $K_2^{\rm ch}$ & $K_3^{\rm ch}$\\ \midrule
0   & 5.515780 & $-70.512453$ & 7.70082(1)\\
0.5 & 6.714019 & $-104.537042$ & 17.53605(2)\\
0.8 & 9.299572 & $-196.504855$ & 64.17932(6)\\ \bottomrule
\end{tabular}
\end{table}

Table~\ref{tab:kernels} shows how each thermal function varies with $|\mu|/m$ at $T=m$. 
At $|\mu|/m=0.8$ the three-thermal kernel is more than eight times its neutral value. Details 
of the quadrature and an independent check before angular integration are given in \appref{app:numbers}.

\section{High-temperature expansion}
\label{sec:hight}

When the temperature is large compared with the mass, a typical particle in the bath has energy of order $T$ and is only weakly affected by a chemical potential of order $m$. For particles with momenta of order $m$, however, the chemical potential can substantially alter the occupation. To determine how these two momentum regions contribute to the approach to the neutral high-temperature result, we expand each thermal sector in the limit
\begin{equation}
T\gg m>|\mu|,\qquad \frac{\mu}{m}\ \hbox{fixed},\qquad \left|\frac{\mu}{m}\right|<1.
\label{eq:highThierarchy}
\end{equation}
This limit keeps the dependence on $\mu/m$ while permitting an expansion in $m/T$. The expansion loses uniformity as the gap closes.
We use the dimensionless variables and constants
\begin{align*}
x&=\frac{m}{T},\qquad r=\frac{\mu}{m},\qquad q=\sqrt{1-r^2},\\
Z_j&=\frac{\zeta'(j)}{\zeta(j)},\qquad
L_T=\ln2-\gamma_E+Z_2 .
\end{align*}

\subsection{One thermal factor}
\label{sec:highTone}

At $\epsilon=0$, the only thermal function in the one-thermal sector is $J_1^{\rm ch}$ defined in Eq.~\eqref{eq:J1},
\begin{equation}
J_1^{\rm ch}=\frac{4}{T^2}\int_0^\infty\!\dd k\,\frac{k^2}{\sqrt{k^2+m^2}}
\left[n_B\!\left(\sqrt{k^2+m^2}-\mu\right)+n_B\!\left(\sqrt{k^2+m^2}+\mu\right)\right].
\label{eq:J1highTstart}
\end{equation}
To isolate the relevant scales, we expand the Bose distributions as
\begin{equation}
n_B(E-\mu)+n_B(E+\mu)
=2\sum_{n=1}^{\infty} \ee^{-nE/T}\cosh\!\left(\frac{n\mu}{T}\right),
\label{eq:BoseserieshighT}
\end{equation}
and use
\begin{equation}
\int_0^\infty\!\dd k\,\frac{k^2}{\sqrt{k^2+m^2}}\,
\ee^{-n\sqrt{k^2+m^2}/T}
=\frac{mT}{n}\,K_1\!\left(\frac{nm}{T}\right),
\label{eq:BesselJ1highT}
\end{equation}
where $K_1$ is the modified Bessel function of the second kind.  Equations~\eqref{eq:J1highTstart}--\eqref{eq:BesselJ1highT} give
\begin{equation}
J_1^{\rm ch}=8\frac{m}{T}\sum_{n=1}^{\infty}\frac{1}{n}
\cosh\!\left(\frac{n\mu}{T}\right)K_1\!\left(\frac{nm}{T}\right).
\label{eq:J1Besselsum}
\end{equation}
The high-temperature expansion of this relativistic Bose--Einstein integral is the Haber--Weldon expansion~\cite{Haber:1981tr}.  Keeping $\mu/m$ fixed gives
\begin{align}
J_1^{\rm ch}=&\frac{4\pi^2}{3}
-4\pi\frac{m}{T}\sqrt{1-\frac{\mu^2}{m^2}}\nonumber\\
&-2\left(\frac{m}{T}\right)^2
\left[\ln\frac{m}{4\pi T}+\gamma_E-\frac12+\frac{\mu^2}{m^2}\right]
+\order\!\left(\frac{m^4}{T^4}\right).
\label{eq:J1highTfull}
\end{align}
Equivalently, the first terms may be written directly in terms of the physical scales as
\begin{align}
J_1^{\rm ch}=&\frac{4\pi^2}{3}
-\frac{4\pi}{T}\sqrt{m^2-\mu^2}\nonumber\\
&-\frac{2}{T^2}\left[m^2\left(\ln\frac{m}{4\pi T}+\gamma_E-\frac12\right)+\mu^2\right]
+\order\!\left(\frac{m^4}{T^4}\right).
\label{eq:J1highTphysical}
\end{align}
The linear term depends on the static propagator mass $\sqrt{m^2-\mu^2}$. The stated remainder at $\epsilon=0$ is also differentiable within a compact subdomain of $|\mu|/m<1$: the zero Matsubara mode gives the displayed static term exactly, while the nonzero modes admit an analytic expansion in $m^2$ and $\mu$, even in $\mu$. After vacuum subtraction the omitted hard terms have total degree at least four in $m,\mu$. The mass and chemical-potential derivatives used below can thus be taken in this expansion.

Equations~\eqref{eq:J1highTfull} and~\eqref{eq:J1highTphysical} describe the three-dimensional thermal function. To obtain the finite Laurent coefficient of the regulated graph one must also expand Eq.~\eqref{eq:J1eps} through $\epsilon^2$ in $\bb_1$ and through $\epsilon$ in $\bb_2$.

\subsection{Two thermal factors}
\label{sec:highTtwo}

The exact two-thermal result is Eq.~\eqref{eq:B2}.  Its pole part is determined by $(J_1^{\rm ch})^2$, and the remaining finite contribution is determined by $K_2^{\rm ch}$, Eq.~\eqref{eq:K2avg}.  Squaring Eq.~\eqref{eq:J1highTfull} gives, to the order required below,
\begin{equation}
(J_1^{\rm ch})^2
=\frac{16\pi^4}{9}
-\frac{32\pi^3}{3}\frac{m}{T}\sqrt{1-\frac{\mu^2}{m^2}}
+\order\!\left(\frac{m^2}{T^2}\ln\frac{T}{m}\right).
\label{eq:J1squaredhighT}
\end{equation}

The term linear in $x$ in the density correction comes from the region in which one thermal momentum is of order $m$ and the other is of order $T$. In \appref{app:thermalasym} we calculate this term and reduce the neutral angular integral exactly before expanding its remaining radial factors. Combining the two contributions gives
\begin{align}
K_2^{\rm ch}={}&\frac{(4\pi)^4}{72}
\left[\ln x+\frac12+Z_{-1}-\ln(4\pi)\right]\nonumber\\
&-\frac{32\pi^3}{3}x
\left[q(\ln x-L_T)+r\arcsin r\right]+\order\!(x^2\ln^2 x).
\label{eq:K2chargedhighT}
\end{align}
At $\mu=0$, the first mass-dependent correction is
$-(32\pi^3/3)x(\ln x-L_T)$, with $32\pi^3/3=330.73362\ldots$ and $L_T=-0.45402948\ldots$.
The remainder is $\order\!(x^2\ln^2 x)$ at fixed $|r|<1$; the expansion does not apply uniformly at the condensation threshold.
At $m/T=0.0004$, the density-dependent terms predict $\Delta K_2=-0.16526$ for $\mu/m=0.5$ and $-0.48814$ for $\mu/m=0.8$. Direct integration of Eq.~\eqref{eq:K2cd} gives $-0.1652181(5)$ and $-0.4880420(17)$, respectively. Here $\Delta K_2$ denotes the difference from the neutral kernel at the same $m/T$. The quoted numerical errors measure the scatter among independent integrations. The asymptotic expression also has a finite-$m/T$ truncation error.

The finite-density correction vanishes identically at $\mu=0$, and Eq.~\eqref{eq:K2chargedhighT} is manifestly even under $\mu\to-\mu$ because $(\mu/m)\arcsin(\mu/m)$ is even.

\subsection{Three thermal factors}
\label{sec:highTthree}

\begin{figure}[htbp]
\centering
\subfloat[Three-line thermal kernel]{\includegraphics[width=.492\linewidth,trim=0 -3 0 -4]{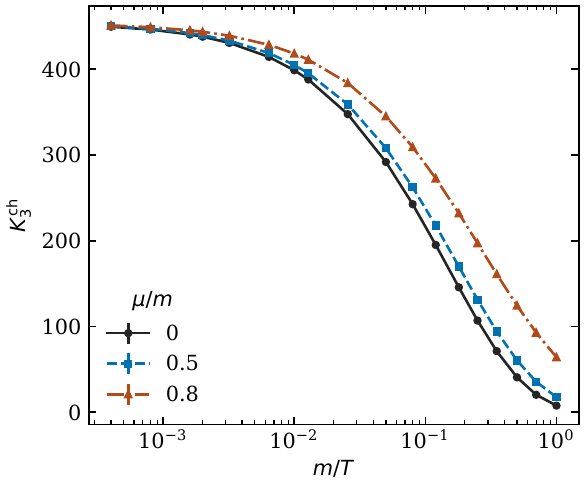}\label{fig:k3full}}%
\hfill
\subfloat[Scaled density correction]{\includegraphics[width=.492\linewidth,trim=-.9 0 -.2 0]{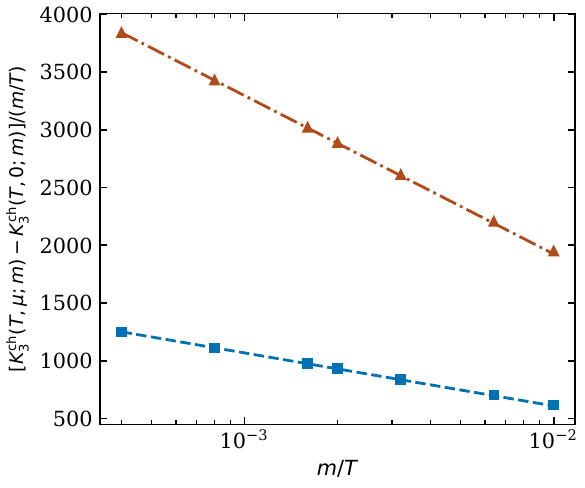}\label{fig:k3density}}
\caption{Chemical-potential dependence of $K_3^{\rm ch}$. In (a), lines connect numerical evaluations of Eq.~\eqref{eq:rad3main} at fixed $\mu/m$. All three curves approach the limit in Eq.~\eqref{eq:k3limit}. In (b), the neutral value is subtracted at the same $m/T$ and the difference is divided by $m/T$. Squares and triangles denote the integrals at $\mu/m=0.5$ and $0.8$, respectively. The curves show the analytic expansion in Eq.~\eqref{eq:DeltaK3scaled}.}
\label{fig:k3}
\end{figure}

The neutral thermal functions $K_2$ and $K_3$ were also
employed by Fernandez and Kneur~\cite{Fernandez:2021}
in their NNLO calculation of the pressure of a real scalar
field within renormalization group optimized perturbation theory. At $\mu=0$ the function $K_3^{\rm ch}(T,0;m)$ still depends on $m/T$. For example, it equals $7.70082(1)$ at $T=m$ (Table~\ref{tab:kernels}). The constant obtained by ABS is the high-temperature limit. At every fixed $|\mu|/m<1$ we find
\begin{equation}
\lim_{\substack{m/T\to0\\ \mu/m\ {\rm fixed}}}K_3^{\rm ch}(T,\mu;m)
=\frac{(4\pi)^4}{48}\left[-\frac7{15}
+\frac{\zeta'(-1)}{\zeta(-1)}-\frac{\zeta'(-3)}{\zeta(-3)}\right]
=453.51485\ldots .
\label{eq:k3limit}
\end{equation}
The leading term comes from momenta of order $T$. In this region both $m/T$ and $\mu/T$ vanish, and the occupations in Eq.~\eqref{eq:rad3main} reduce to those of the massless neutral gas~\cite{Andersen:2000zn}. The approach to the limit carries the dependence on $\mu$. Figure~\ref{fig:k3} shows both the full kernel and the first correction due to charge.

Matching the hard- and soft-momentum expansion of the full unrenormalized basketball with its thermal decomposition, as detailed in \appref{app:threehighT}, yields the complete first mass-dependent correction,
\begin{equation}
\begin{aligned}
K_3^{\rm ch}(T,\mu;m)={}&K_{30}+16\pi^3x
\big[3q\ln x+q\mathcal C\\
&\hspace{22mm}+4q\ln q+r\arcsin r\big]+\order\!(x^2\ln(1/x)),
\end{aligned}
\label{eq:K3chargedhighT}
\end{equation}
where $K_{30}$ is the constant in Eq.~\eqref{eq:k3limit}, and
\begin{align}
\mathcal C&=2Z_{-1}-2+4\ln2-2\ln\pi-L_T\nonumber\\
&=2.9072658768\ldots .
\label{eq:K3constant}
\end{align}
In particular, its neutral limit is
\begin{equation}
K_3^{\rm ch}(x,0)=K_{30}+48\pi^3x
\left[\ln x+\frac{\mathcal C}{3}\right]+\order\!(x^2\ln(1/x)).
\label{eq:K3neutralhighT}
\end{equation}
The coefficient of $x\ln x$ at arbitrary fixed chemical-potential ratio is $48\pi^3q$. For comparison with the difference plotted in Fig.~\ref{fig:k3}\subref{fig:k3density}, the same expansion gives
\begin{align}
\frac{K_3^{\rm ch}(x,r)-K_3^{\rm ch}(x,0)}{x}
={}&48\pi^3(q-1)\ln x\nonumber\\
&+16\pi^3\big[(q-1)\mathcal C+4q\ln q+r\arcsin r\big]
+\order\!(x\ln(1/x)).
\label{eq:DeltaK3scaled}
\end{align}
The expression is even under $\mu\to-\mu$. The direct numerical integration of Eq.~\eqref{eq:rad3main}, described in \appref{app:numbers}, verifies both the logarithmic and finite coefficients in the limit $x\to0$. Equation~\eqref{eq:K3chargedhighT} is an asymptotic result for fixed $|r|<1$, whereas Eq.~\eqref{eq:rad3main} defines the kernel throughout the normal phase.

\section{Low-temperature expansion}
\label{sec:lowt}

In the opposite limit, the thermal part of the basketball is governed by the few particles and antiparticles present in the bath. Their Boltzmann weights retain the charge of each excitation and determine how rapidly each thermal sector vanishes as the gas approaches the vacuum. Creating the favored charge at rest costs $m-|\mu|$ in the grand canonical ensemble, so the dilute regime requires
\begin{equation}
T\ll m-|\mu|,\qquad |\mu|<m.
\label{eq:lowThierarchy}
\end{equation}
In stating the power remainders below we take $T/m\to0$ at fixed $|\mu|/m<1$. Higher windings are then exponentially suppressed relative to the first winding and are smaller than any power of $T/m$. The dominant momenta are nonrelativistic, with
\begin{equation}
k_i\sim\sqrt{mT},
\qquad
E_i=m+\frac{k_i^2}{2m}+\order\!\left(\frac{k_i^4}{m^3}\right),
\label{eq:lowTNRenergy}
\end{equation}
and the Bose distribution becomes
\begin{equation}
n_B(E_i-\sigma c_i\mu)
=\exp\!\left[-\frac{E_i-\sigma c_i\mu}{T}\right]
+\order\!\left(\exp\!\left[-\frac{2(E_i-\sigma c_i\mu)}{T}\right]\right).
\label{eq:lowTBose}
\end{equation}
We keep the leading Boltzmann weight for each choice of thermal lines. Higher windings of a single occupation factor can contribute at the same exponential order as terms with several thermal lines.

\subsection{One thermal factor}
\label{sec:lowTone}

The first winding of each occupation dominates Eq.~\eqref{eq:J1Besselsum}. At $\epsilon=0$ this gives
\begin{equation}
J_1^{\rm ch}\sim4\sqrt{\frac{2\pi m}{T}}\,\ee^{-m/T}\cosh\frac{\mu}{T}.
\end{equation}
Keeping $\epsilon$ in the thermal measure gives Eq.~\eqref{eq:J1lowTeps} of \appref{app:thermalasym}, as required when this factor multiplies vacuum poles.

\subsection{Two thermal factors}
\label{sec:lowTtwo}

The dominant nonrelativistic contribution comes from opposite energy signs, for which the vacuum bubble samples nearly zero four-momentum. For equal signs its finite kernel vanishes at the two-particle threshold. \appref{app:thermalasym} evaluates the Boltzmann integrals for both charge assignments.

There is one $++$ pair, one $--$ pair, and four $+-$ pairs in Eq.~\eqref{eq:K2avg}.  Consequently the leading charge-averaged result is
\begin{align}
K_2^{\rm ch}=&-\frac{32\pi}{3}\frac{m}{T}\ee^{-2m/T}
\left[1+2\cosh\!\left(\frac{2\mu}{T}\right)\right]
\nonumber\\
&+\order\!\left(\ee^{-2(m-|\mu|)/T}\right).
\label{eq:K2lowT}
\end{align}
The remainder in Eq.~\eqref{eq:K2lowT} includes the equal-sign threshold terms, which are down by one power of $T/m$ relative to the leading $+-$ contribution at the same smallest Boltzmann exponent.  In particular, for fixed nonzero $\mu$,
\begin{equation}
K_2^{\rm ch}\sim-\frac{32\pi}{3}\frac{m}{T}
\ee^{-2(m-|\mu|)/T},
\qquad T\to0.
\label{eq:K2lowTgap}
\end{equation}
At $\mu=0$, Eq.~\eqref{eq:K2lowT} reduces instead to
\begin{equation}
K_2^{\rm ch}(T,0;m)\sim-32\pi\frac{m}{T}\ee^{-2m/T}.
\label{eq:K2lowTneutral}
\end{equation}

\subsection{Three thermal factors}
\label{sec:lowTthree}

The three-thermal term has a further kinematic enhancement. In Eq.~\eqref{eq:B3PV} the two configurations with $\sigma+\tau+\upsilon=\pm3$ give a denominator of order $m^2$. For the other six configurations,
\begin{equation}
\sigma+\tau+\upsilon=\pm1,
\label{eq:K3lowTenhancedsigns}
\end{equation}
the rest-mass terms cancel, leaving a principal-value denominator of order $mT$. These configurations dominate the dilute limit.

For each enhanced configuration the nonrelativistic energy denominator is an indefinite quadratic form. An orthogonal change of variables reduces its Gaussian average to the principal-value integral evaluated in \appref{app:thermalasym}.

All six sign choices in Eq.~\eqref{eq:K3lowTenhancedsigns} give the same Gaussian integral after relabelling or simultaneous sign reversal.  For a $++-$ charge triplet their chemical weights sum to
\begin{equation}
\ee^{3\mu/T}+\ee^{-3\mu/T}+2\ee^{\mu/T}+2\ee^{-\mu/T}
=2\cosh\!\left(\frac{3\mu}{T}\right)+4\cosh\!\left(\frac{\mu}{T}\right).
\label{eq:K3lowTchargeweights}
\end{equation}
The $+--$ triplet gives the same result by charge conjugation. Restoring the factors $(2E_i)^{-1}\simeq(2m)^{-1}$ in Eq.~\eqref{eq:B3PV} and using the normalization in Eqs.~\eqref{eq:K3avg} and~\eqref{eq:B3}, one finds
\begin{align}
K_3^{\rm ch}=&(2\pi)^{3/2}\sqrt{\frac{m}{T}}\,\ee^{-3m/T}
\left[2\cosh\!\left(\frac{3\mu}{T}\right)+4\cosh\!\left(\frac{\mu}{T}\right)\right]
\nonumber\\
&+\order\!\left(\sqrt{\frac{T}{m}}\,\ee^{-3(m-|\mu|)/T}\right).
\label{eq:K3lowT}
\end{align}
For fixed nonzero $\mu$, the first hyperbolic cosine contains the least suppressed term and therefore
\begin{equation}
K_3^{\rm ch}\propto \sqrt{\frac{m}{T}}\,
\ee^{-3(m-|\mu|)/T}.
\label{eq:K3lowTgap}
\end{equation}
Finally, Eq.~\eqref{eq:B3} gives
\begin{align}
\bb_3=&\frac{4(2\pi)^{3/2}}{(4\pi)^6}
 m^{1/2}T^{7/2}\ee^{-3m/T}
\left[2\cosh\!\left(\frac{3\mu}{T}\right)+4\cosh\!\left(\frac{\mu}{T}\right)\right]
\nonumber\\
&+\order\!\left(m^{-1/2}T^{9/2}\ee^{-3(m-|\mu|)/T}\right).
\label{eq:B3lowT}
\end{align}

The leading low-temperature terms in Eqs.~\eqref{eq:J1lowTeps}, \eqref{eq:K2lowT}, and~\eqref{eq:K3lowT} are organized by the number of thermal lines. Higher windings on a single line also contribute to higher powers of the fugacity. At fixed $|\mu|<m$ all three thermal sectors vanish exponentially and $\bb(T,\mu;m)\to\bb_0$.

\section{The basketball contribution to the grand potential}
\label{sec:finalchecks}

We now assemble the thermal sectors to obtain the basketball contribution to the grand potential. Keeping the poles explicit at this stage identifies the terms that must cancel against the other diagrams and counterterms in the pressure. The same expression also permits a direct check against the neutral scalar integral at $\mu=0$.

\subsection{Ultraviolet structure}
\label{sec:result}

Combining Eqs.~\eqref{eq:B0}, \eqref{eq:B1}, \eqref{eq:B2}, and \eqref{eq:B3} according to Eq.~\eqref{eq:cutdecomp}, we find
\begin{align}
\begin{aligned}
\bb(T,\mu;m)=\frac{1}{(4\pi)^6}
\left(\frac{\overline M}{m}\right)^{6\epsilon}
\Bigg\{&m^4\left[\frac{2}{\epsilon^3}+\frac{23}{3\epsilon^2}+\frac{35+\pi^2}{2\epsilon}+C_0\right]\\
&+4m^2T^2J_1^{\rm ch}\left[-\frac{3}{2\epsilon^2}-\frac{17}{4\epsilon}+C_1\right]\\
&+6T^4\left[\left(\frac1\epsilon+2\right)(J_1^{\rm ch})^2+K_2^{\rm ch}\right]
+4T^4K_3^{\rm ch}\Bigg\}.
\end{aligned}
\label{eq:finalB}
\end{align}
The powers of $m$ and $T$ in Eq.~\eqref{eq:finalB} give each sector mass dimension four, while $J_1^{\rm ch}$, $K_2^{\rm ch}$ and $K_3^{\rm ch}$ are dimensionless. The finite kernels $K_2^{\rm ch}$ and $K_3^{\rm ch}$ are evaluated at $\epsilon=0$, while $J_1^{\rm ch}$ in the pole terms retains the $\epsilon$ dependence defined in Eq.~\eqref{eq:J1eps}.  Equation~\eqref{eq:finalB} is therefore understood through order $\epsilon^0$ in the Laurent expansion. Its high-temperature expansion through first order in $m/T$ is given in Eq.~\eqref{eq:basketHTfull}; matching to this result yields Eq.~\eqref{eq:K3chargedhighT}.  The grand-potential contribution is obtained from Eq.~\eqref{eq:master},
\begin{equation}
\mathcal F_{\rm B}=-\frac{\lambda^2}{18}\bb(T,\mu;m).
\end{equation}
The poles in Eq.~\eqref{eq:finalB} arise from the vacuum graph and its vacuum subgraphs. The pressure through order $\lambda^2$ also includes the connected graph with a tadpole at each vertex and the counterterm insertions. Their combination implements renormalization with vacuum counterterms~\cite{Marko:2014hea,Andersen:2006ys}.

\section{Pressure and charge susceptibility}
\label{sec:pressure}

We combine the basketball with the other connected diagrams at the same order to obtain the renormalized pressure of the normal gas. Differentiation with respect to $\mu$ then gives the charge susceptibility. Comparing the two observables reveals how charge fluctuations probe the low-momentum modes.

We fix the additive constant in the pressure by $P(0,0)=0$, take $m$ to be the zero-temperature pole mass, and define $\lambda=\lambda_{\overline{\rm MS}}(\overline M)$ for the interaction in Eq.~\eqref{eq:Sint}. This choice removes vacuum mass shifts from the one-particle Boltzmann factor. It also specifies the finite terms accompanying the basketball. ABS give their neutral result in both running and physical parameters~\cite{Andersen:2000zn}; here the coupling is the running $O(2)$ coupling throughout.

\subsection{The equation of state}

After vacuum subtraction, the one-loop diagram gives the pressure of the ideal charged gas at the same $T$, $\mu$, and pole mass $m$,
\begin{equation}
P_0=-T\int\frac{\dd^3 k}{(2\pi)^3}\sum_{s=\pm1}
\ln\!\left[1-\ee^{-(E_k-s\mu)/T}\right].
\label{eq:Pideal}
\end{equation}
Two one-dimensional thermal integrals suffice for the remaining diagrams apart from the basketball. Write $A$ for the thermal tadpole and $J_{\rm th}$ for the thermal part of the loop with a mass insertion,
\begin{align}
 A&=-\frac{\partial P_0}{\partial m^2}
 =\frac{1}{4\pi^2}\int_0^\infty\!\dd k\,\frac{k^2}{E_k}
 \sum_{s=\pm1}n_B(E_k-s\mu)
 =\frac{T^2}{(4\pi)^2}J_1^{\rm ch}\big|_{\epsilon=0},\label{eq:pressureA}\\
 J_{\rm th}&=-\frac{\partial A}{\partial m^2}
 =\frac{1}{8\pi^2}\int_0^\infty\!\frac{\dd k}{E_k}
 \sum_{s=\pm1}n_B(E_k-s\mu).
 \label{eq:pressureD}
\end{align}
Both mass derivatives hold $T,\mu$ fixed. An integration by parts in $k$ gives the last integral in Eq.~\eqref{eq:pressureD}.

At one quartic vertex the two contractions of $(\phi^*\phi)^2$ give the figure-eight contribution. At two vertices the connected contractions comprise the basketball and a graph with a tadpole at each vertex and two propagators joining the vertices. Combining these graphs with the vacuum counterterms as detailed in \appref{app:pressure} gives
\begin{align}
P(T,\mu)=&P_0-\frac{\lambda}{3}A^2
+\lambda^2 A^2\left[\frac{2J_{\rm th}}{9}
+\frac{5\ln(\overline M^2/m^2)+6}{9(4\pi)^2}\right]\nonumber\\
&+\frac{\lambda^2 T^4}{(4\pi)^6}
\left(\frac{K_2^{\rm ch}}{3}+\frac{2K_3^{\rm ch}}{9}\right)
+\order(\lambda^3).
\label{eq:physicalpressure}
\end{align}
All integrals in Eq.~\eqref{eq:physicalpressure} can be evaluated in three spatial dimensions. The tadpole $A$ has mass dimension two and $J_{\rm th}$ is dimensionless. Thus every pressure term has mass dimension four. At a common rescaling of $T,m,\mu,\overline M$ by a positive factor, with $\lambda$ fixed, $P/T^4$ and $\chi_Q/T^2$ are invariant. The leading interaction lowers the pressure at fixed $\mu$ for $\lambda>0$. At the next order the two kernels enter with different weights, fixed by the same vertex normalization as the figure-eight. As a check, the explicit scale derivative of the logarithm cancels the running of $-\lambda A^2/3$ under $\dd\lambda/\dd\ln\overline M=10\lambda^2/[3(4\pi)^2]+\order(\lambda^3)$. Equation~\eqref{eq:physicalpressure} is a strict expansion at fixed $m,T,\mu$ in the gapped regime. If thermal self-energy corrections become comparable to $m^2-\mu^2$, the soft modes require resummation.

\subsection{Response to a charge chemical potential}

For $\chi_Q=(\partial^2 P/\partial\mu^2)_T$, primes below denote derivatives with respect to $\mu$ at fixed $T,m,\lambda,\overline M$. The ideal-gas susceptibility $\chi_0=\partial^2P_0/\partial\mu^2$ is
\begin{equation}
\chi_0=\frac1T\int\frac{\dd^3k}{(2\pi)^3}
\sum_{s=\pm1}n_B(E_k-s\mu)[1+n_B(E_k-s\mu)].
\end{equation}
Differentiating Eq.~\eqref{eq:physicalpressure} gives the response at arbitrary $|\mu|<m$,
\begin{align}
\chi_Q=&\chi_0
+2\big[(A')^2+AA''\big]\!
\left\{-\frac{\lambda}{3}
+\lambda^2\left[\frac{2J_{\rm th}}{9}
+\frac{5\ln(\overline M^2/m^2)+6}{9(4\pi)^2}\right]\right\}\nonumber\\
&+\frac{2\lambda^2}{9}\left[4AA'J_{\rm th}'+A^2J_{\rm th}''\right]
+\frac{\lambda^2 T^4}{(4\pi)^6}
\left[\frac{(K_2^{\rm ch})''}{3}+\frac{2(K_3^{\rm ch})''}{9}\right]
+\order(\lambda^3).
\label{eq:physchi}
\end{align}
The derivatives can be evaluated under the convergent thermal integrals. In particular, each product of occupations $n_i=n_B(E_i-q_i\mu)$, with $q_i=\sigma_i c_i$, obeys
\begin{equation}
 \frac{\partial^2}{\partial\mu^2}\prod_i n_i
 =\frac{\prod_i n_i}{T^2}
 \left\{\left[\sum_i q_i(1+n_i)\right]^2+
 \sum_i n_i(1+n_i)\right\}.
 \label{eq:muweightdd}
\end{equation}
The angular functions multiplying these products are independent of $\mu$. In the variables $x=m/T$ and $r=\mu/m$, the kernel derivatives in Eq.~\eqref{eq:physchi} are $(K_j^{\rm ch})''=m^{-2}\partial_r^2 K_j^{\rm ch}(x,r)$ at fixed $x$ ($j=2,3$). The factor $m^{-2}$ gives the kernel contributions to $\chi_Q$ mass dimension two. At $\mu=0$, $A'=J_{\rm th}'=0$ and the net charge density vanishes. The terms with $q_iq_j$ in Eq.~\eqref{eq:muweightdd} survive in the susceptibility, so replacing each occupation by its separate charge average before differentiating would miss part of the three-loop response. At fixed $|\mu|<m$, the thermal factors and their derivatives vanish exponentially as $T\to0$. The subtracted pressure and $\chi_Q$ therefore both vanish in this limit.

\begin{table}[htbp]
\centering
\caption{Expansion coefficients at $T=m=\overline M$. Each row gives the coefficients of $1,\lambda,\lambda^2$ for the indicated dimensionless observable. Parentheses denote conservative estimates of the numerical uncertainty in the last digits.}
\label{tab:pressure}
\begin{tabular}{lrrrr}\toprule
Observable & $\mu/m$ & $1$ & $\lambda$ & $\lambda^2$\\ \midrule
$P/T^4$      & 0   & 0.171889 & $-4.06680\times10^{-4}$ & $3.643612(1)\times10^{-6}$\\
$\chi_Q/T^2$ & 0   & 0.199131 & $-1.28059\times10^{-3}$ & $2.340799(1)\times10^{-5}$\\
$P/T^4$      & 0.5 & 0.197817 & $-6.02566\times10^{-4}$ & $8.175713(1)\times10^{-6}$\\
$\chi_Q/T^2$ & 0.5 & 0.253745 & $-3.53008\times10^{-3}$ & $1.480399(1)\times10^{-4}$\\ \bottomrule
\end{tabular}
\end{table}
Table~\ref{tab:pressure} illustrates the different sensitivities of the pressure and its curvature. Increasing $\mu/m$ from zero to $0.5$ at $T=m$ roughly doubles the order-$\lambda^2$ pressure coefficient and increases the corresponding susceptibility coefficient by a factor of six. We evaluated the one-dimensional integrals by adaptive quadrature and used the two parametrizations and independent scrambles described in \appref{app:numbers} for $K_3^{\rm ch}$. The susceptibility coefficients were obtained with a five-point second derivative of the pressure, using common quadrature points at the shifted chemical potentials. Step sizes $0.002T$, $0.004T$ and $0.008T$ give stable results within the quoted precision. Direct integration of the differentiated occupations in Eq.~\eqref{eq:muweightdd}, with eight independent scrambles of $2^{15}$ points, independently checks these results at the precision of that lower-statistics evaluation.

\subsection{Order-by-order comparison and thermodynamic stability}

The coefficients in Table~\ref{tab:pressure} describe an expansion at fixed $T$ and $\mu$. The pressure through first order is $P_0-\lambda A^2/3$. At fixed $T,\mu$ a repulsive coupling therefore lowers the pressure relative to the ideal gas. The corresponding susceptibility correction is also negative since $A>0$ and $A''>0$. In the grand canonical ensemble the density adjusts to the interaction at fixed $\mu$. At $T=m=\overline M$, $\mu=0$ and $\lambda=0.5$, the successive values of $P/T^4$ are $0.17188891$, $0.17168557$ and $0.17168648$ (ideal, first and second order). For $\chi_Q/T^2$ they are $0.19913129$, $0.19849099$ and $0.19849684$. In each case the second-order term restores a small part of the first-order decrease.

Charge conservation and the grand canonical trace $Z={\rm Tr}\,\exp[-(H-\mu Q)/T]$ give the stability criterion
\begin{equation}
 \chi_Q=\frac{\partial^2 P}{\partial\mu^2}
 =\frac{\langle Q^2\rangle-\langle Q\rangle^2}{VT}\geq0 .
 \label{eq:chargevariance}
\end{equation}
Convexity thus constrains the full pressure as a function of $\mu$. The Taylor coefficients in $\lambda$ may have either sign. Moreover, the coefficient of $\lambda^2$ depends on the coupling convention and scale, with the scale variation compensated by the first-order term through this order.

Figure~\ref{fig:pressureorders} shows $P/P_0$ as a function of $T/m$, with the ideal pressure evaluated at the same $T$, $m$, and $\mu$ as the interacting pressure. This normalization follows the free-energy ratio used by ABS for a real scalar field~\cite{Andersen:2000zn}. ABS specify their coupling through vacuum scattering. For the charged gas we set $\overline M=T$ at each temperature and take $\lambda_{\overline{\rm MS}}(T)=0.125$ or $0.5$. For Fig.~\ref{fig:chiorders}, we first differentiate at fixed $T,m,\lambda,\overline M$ and then evaluate the susceptibility along the same temperature scan.

\definecolor{densityBlue}{rgb}{0,0.447,0.698}
\definecolor{densityOrange}{rgb}{0.737,0.294,0.071}
\newcommand{\plotlegend}{%
  {\small $\mu/m$\quad
   \textcolor{black}{\rule[.5ex]{5mm}{.9pt}}\, $0$\quad
   \textcolor{densityBlue}{\rule[.5ex]{5mm}{.9pt}}\, $0.5$\quad
   \textcolor{densityOrange}{\rule[.5ex]{5mm}{.9pt}}\, $0.8$\par}%
  \vspace{.5ex}}
\begin{figure}[htbp]
\centering
\plotlegend
\subfloat[$\lambda_{\overline{\rm MS}}(T)=0.125$]{\includegraphics[width=.492\linewidth]{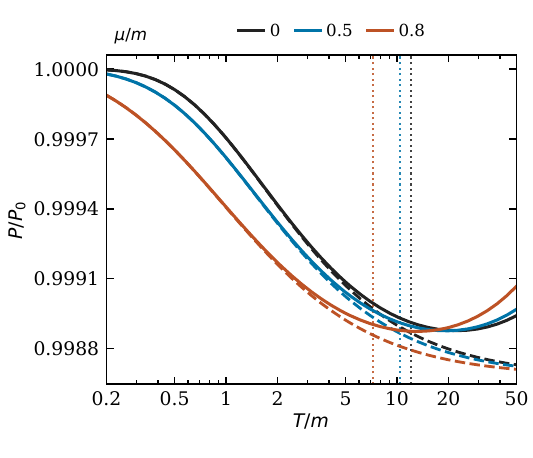}\label{fig:pressureordersa}}%
\hfill
\subfloat[$\lambda_{\overline{\rm MS}}(T)=0.5$]{\includegraphics[width=.492\linewidth,trim=-8.2 -1.37 -.16 -.06]{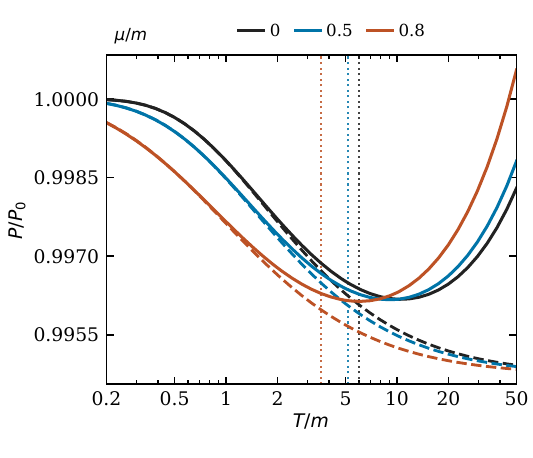}\label{fig:pressureordersb}}
\caption{Pressure normalized to the ideal charged-gas pressure at the same $T,\mu,m$. Dashed curves include terms through $\lambda$ and solid curves through $\lambda^2$. Each vertical dotted line marks $\lambda T^2/[18(m^2-\mu^2)]=1$ for the curve of the same color. At higher temperatures the curves illustrate the behavior of the strict perturbative expansion.}
\label{fig:pressureorders}
\end{figure}
\begin{figure}[htbp]
\centering
\plotlegend
\subfloat[$\lambda_{\overline{\rm MS}}(T)=0.125$]{\includegraphics[width=.492\linewidth,trim=-10.3 -.94 -.2 0]{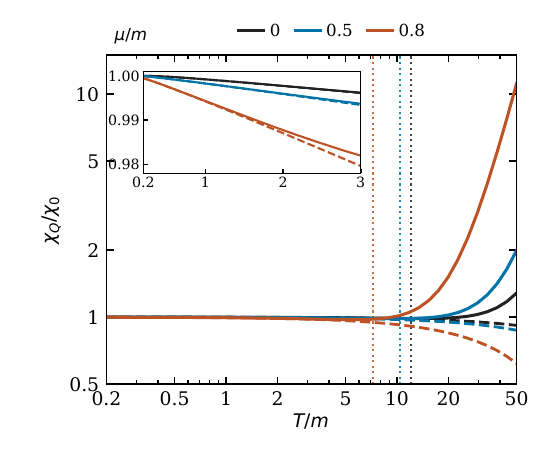}\label{fig:chiordersa}}%
\hfill
\subfloat[$\lambda_{\overline{\rm MS}}(T)=0.5$]{\includegraphics[width=.492\linewidth]{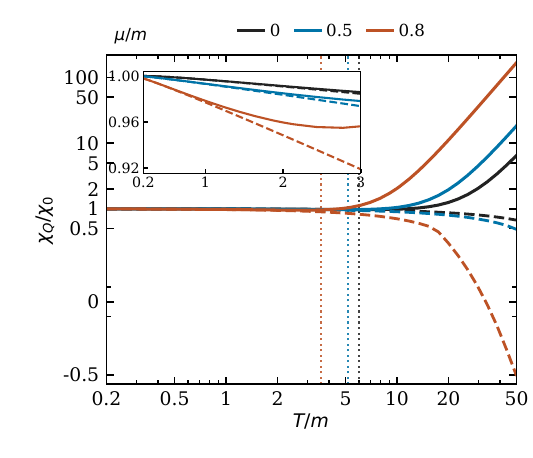}\label{fig:chiordersb}}
\caption{Charge susceptibility normalized to its ideal value. Colors, line styles and thermal-mass thresholds follow Fig.~\ref{fig:pressureorders}. The insets show $0.2\le T/m\le3$ on linear axes. The main ordinate is logarithmic for positive ratios above $0.5$. Panel~(b) uses a symmetric logarithmic scale with a linear interval $|\chi_Q/\chi_0|\le0.5$ to display the zero crossing of the first-order curve.}
\label{fig:chiorders}
\end{figure}

At $\lambda=0.5$ and $\mu/m=0.5$, increasing $T/m$ from 1 to 5 increases the separation between the two pressure ratios from $1.0\times10^{-5}$ to $2.9\times10^{-4}$. Over the same interval the separation in $\chi_Q/\chi_0$ grows from $1.5\times10^{-4}$ to $1.9\times10^{-2}$. The two figures use the full thermal integrals for every coefficient. At still higher $T/m$ the growing separation signals sensitivity to repeated thermal mass insertions. For example, at $T/m=50$, $\lambda=0.5$ and $\mu/m=0.8$, the first-order susceptibility is negative and the second-order truncation overshoots $\chi_0$ by more than two orders of magnitude. The negative value conflicts with Eq.~\eqref{eq:chargevariance} and diagnoses the failure of fixed-order perturbation theory in this regime.

\subsection{High-temperature pressure and susceptibility}

The high-temperature limit relates the signs of the leading interaction corrections to the static mode. We write $P=P_0+\lambda P_1+\lambda^2 P_2+\order(\lambda^3)$ and $\chi_Q=\chi_0+\lambda\chi_1+\lambda^2\chi_2+\order(\lambda^3)$, so the $P_j$ and $\chi_j$ below are coefficients without the coupling factors. Set $s=\sqrt{m^2-\mu^2}$, the mass of the free static propagator. First form the weak-coupling coefficients, then expand each at $m/T\ll1$ with fixed $|\mu|/m<1$ and $\overline M/T$ of order unity. The ideal-gas expansion~\cite{Haber:1981tr} starts with
\begin{align}
 P_0&=\frac{\pi^2 T^4}{45}
 +\left(\frac{\mu^2}{6}-\frac{m^2}{12}\right)T^2
 +\frac{Ts^3}{6\pi}+\order\!\left(m^4\ln(T/m)\right),\\
 \chi_0&=\frac{T^2}{3}-\frac{T(m^2-2\mu^2)}{2\pi s}
 +\order(m^2).
\end{align}
Here and below, the two derivatives with respect to $\mu$ are taken at fixed $m$ before evaluating the result at any chosen $\mu/m$. The logarithmic term of order $m^4$ in the ideal pressure is independent of $\mu$: the static integral gives the displayed term in $s^3$ exactly, while the logarithm from the hard quartic terms is fixed by the chemical-potential-independent vacuum divergence. The remaining hard quartic terms give $\order(m^2)$ in $\chi_0$.
 
Equation~\eqref{eq:J1highTphysical} and the mass derivative in Eq.~\eqref{eq:pressureD} give
\begin{align*}
 A={}&\frac{T^2}{12}-\frac{Ts}{4\pi}
 -\frac{m^2[\ln(m/(4\pi T))+\gamma_E-1/2]+\mu^2}{8\pi^2}
 +\order(m^4/T^2),\\
 J_{\rm th}={}&\frac{T}{8\pi s}
 +\frac{\ln(m/(4\pi T))+\gamma_E}{8\pi^2}
 +\order(m^2/T^2).
\end{align*}
Inserting these expressions into Eq.~\eqref{eq:physicalpressure} yields
\begin{align}
 P_1&=-\frac{T^4}{432}+\frac{T^3s}{72\pi}
 +\order\!\left(T^2m^2\ln(T/m)\right),\nonumber\\
 P_2&=\frac{T^5}{5184\pi s}+\order(T^4),\label{eq:highPcoeff}\\
 \chi_1&=-\frac{T^3m^2}{72\pi s^3}+\order(T^2),\nonumber\\
 \chi_2&=\frac{T^5(m^2+2\mu^2)}{5184\pi s^5}+\order\!\left(\frac{T^3}{m}\ln\frac{T}{m}\right).
 \label{eq:highChicoeff}
\end{align}
The density-independent $-T^4/432$ term drops out of $\chi_1$. The next term in $P_1$ is therefore essential for the leading susceptibility. The logarithm at order $m^2T^2$ in $P_1$ is independent of $\mu$, which leaves an $\order(T^2)$ remainder in $\chi_1$.

At order $\lambda^2$ the leading inverse power of $s$ comes from $A^2J_{\rm th}$. The terms of order $T^4\ln x$ in $P_2$ cancel: the coefficients from $2A^2J_{\rm th}/9$, the explicit scale logarithm, and $K_2^{\rm ch}$ in Eq.~\eqref{eq:physicalpressure} are respectively $2,-5,3$ in units of $T^4\ln x/(10368\pi^2)$. The remaining term of order $T^4$ is independent of $\mu$. In particular, the product of the term linear in $s$ in $A^2$ and the leading $1/s$ term in $J_{\rm th}$ is independent of $s$.

The first omitted charge-dependent terms in $P_2$ are at most of order $mT^3\ln(T/m)$. For the two chemical-potential derivatives of the kernel combination, one may use the Euclidean matching in Eqs.~\eqref{eq:basketHTfull} and~\eqref{eq:K2K3matching}: the hard leading term is independent of $\mu$; the linear soft term depends on $s$. Differentiating the hard and soft propagators before integration costs at most one inverse power of $T$ or $m$, respectively, per derivative. At fixed $|r|<1$, away from the gap closure, the higher powers of $x$ in that expansion remain subleading after differentiation. The derivatives of the first omitted terms in $P_2$ are thus of order at most $(T^3/m)\ln(T/m)$, as stated in Eq.~\eqref{eq:highChicoeff}. This does not assume that an arbitrary pointwise asymptotic remainder can be differentiated.

Since $P_0\sim\pi^2T^4/45$ and $\chi_0\sim T^2/3$, the vertical separations of the two truncations in Figs.~\ref{fig:pressureorders} and~\ref{fig:chiorders} have the leading high-temperature forms
\begin{equation}
\frac{\lambda^2 P_2}{P_0}\sim
\frac{5\lambda^2}{576\pi^3}\frac{T}{s},
\qquad
\frac{\lambda^2\chi_2}{\chi_0}\sim
\frac{\lambda^2}{1728\pi}\frac{T^3(m^2+2\mu^2)}{s^5}.
\end{equation}
At fixed $\mu/m$ the pressure separation thus grows linearly in $T/m$, while the susceptibility separation grows cubically. These statements concern the strict expansion coefficients.

The range of the strict expansion can be read from the leading thermal mass shift, $\Pi_T=2\lambda A/3\simeq\lambda T^2/18$. Expanding the static-mode contribution $T(s^2+\Pi_T)^{3/2}/(6\pi)$ reproduces both the term linear in $s$ at order $\lambda$ and the term proportional to $1/s$ at order $\lambda^2$ in Eq.~\eqref{eq:highPcoeff}. Using successive terms as approximations requires $\lambda T^2/[18(m^2-\mu^2)]\ll1$ in addition to $m/T\ll1$. The growth of the susceptibility coefficients at small $s$ signals the need to resum the static mode as this hierarchy is lost. Figures~\ref{fig:pressureorders} and~\ref{fig:chiorders} use the unexpanded thermal integrals in Eqs.~\eqref{eq:physicalpressure} and~\eqref{eq:physchi}.

\section{Conclusions}\label{sec:conclusions}

We have obtained the massive three-loop basketball integral for a charged scalar field in the normal phase, $|\mu|<m$. Charge conservation fixes the particle and antiparticle weights in the two- and three-line thermal kernels. Their values at $\mu=0$ reproduce the neutral integrals of Andersen, Braaten and Strickland~\cite{Andersen:2000zn}. Their second derivatives at $\mu=0$ retain the correlations between the charges of the cut lines. In the dilute limit the gap $m-|\mu|$ controls the Boltzmann suppression, and the basketball approaches its chemical-potential-independent vacuum value. At high temperature, we derived the analytic corrections through first order in $m/T$ for both the two- and three-thermal-line kernels at fixed $|\mu|/m<1$. The three-thermal kernel approaches the same massless limit for every such charge ratio, with a logarithmic coefficient proportional to the static-mass ratio $\sqrt{1-\mu^2/m^2}$ and a finite coefficient determined analytically. Direct numerical evaluations of the radial integrals confirm these asymptotic results.

Combining the basketball with the other connected diagrams gives the pressure and its charge susceptibility through order $\lambda^2$. Expressing the pressure in terms of the vacuum pole mass absorbs the one-thermal-line sunset contribution into mass renormalization. At $T=m$, $\mu=0$, and $\overline M=T$, repulsive interactions lower both observables at first order. The second-order correction offsets a small fraction of that decrease. At high temperature and fixed $|\mu|/m<1$, the leading second-order corrections to $P/P_0$ and $\chi_Q/\chi_0$ grow as $T/m$ and $(T/m)^3$, respectively. Two derivatives with respect to $\mu$ amplify the dependence on the static mass $\sqrt{m^2-\mu^2}$. Once $\lambda T^2/18$ becomes comparable to $m^2-\mu^2$, the static mode requires resummation. The negative first-order susceptibility in Fig.~\ref{fig:chiorders} illustrates the loss of perturbative control.

One application is Bose--Einstein condensation at fixed charge density, studied at one loop by Benson, Bernstein and Dodelson~\cite{Benson:1991nj}. Our pressure fixes the normal-phase grand potential and gives the corresponding density through $n_Q=(\partial P/\partial\mu)_T$. Extending the calculation to the phase boundary would require the condensate-dependent effective potential and a resummation of soft modes near criticality. The stationarity condition and the fixed-charge constraint would then determine the equilibrium condensate and chemical potential together.

The finite-density kernels provide a weak-coupling benchmark for resummed calculations, including optimized perturbation theory for coupled complex scalars~\cite{Silva:2023jrk}. They also provide the zero-field limit for extensions to external fields. Previous work has studied symmetry restoration for a charged scalar in a magnetic field~\cite{Duarte:2011ph} and symmetry breaking for two coupled complex scalars~\cite{Farias:2021ult}. Using magnetic-field-dependent propagators in the basketball would allow one to determine how Landau-level occupations affect the charge response. An electric background raises the additional question of vacuum persistence, since the effective action can acquire an imaginary part~\cite{Tavares:2024edx}.

\section*{Acknowledgments}
		
R.O.R. acknowledges partial support from the Conselho
Nacional de Desenvolvimento Cient\'{\i}fico e Tecnol\'ogico (CNPq),
Grants No.~319307/2025-5 and No.~404964/2025-7, and from Funda\c{c}\~ao Carlos Chagas Filho
de Amparo \`a Pesquisa do Estado do Rio de Janeiro (FAPERJ), Grant
No. E-26/200.415/2026. We thank Lo\"ic Fernandez and Jean-Lo\"ic Kneur for
helpful discussions on the thermal function $K_3$
at vanishing chemical potential.

\section*{Use of AI-assisted tools}
The authors acknowledge the use of AI-assisted tool (OpenAI's ChatGPT) for language editing and 
text refinement during the preparation of this manuscript. All scientific content, derivations, 
and conclusions are solely those of the authors

\appendix

\section{Wick multiplicities in the real basis}
\label{app:index}

Counting contractions in the two-component real field gives an independent check of the symmetry factor obtained in the charge basis. Only contractions joining distinct vertices contribute to this check.

We expand the vertex polynomial as $\phi_1^4+2\phi_1^2\phi_2^2+\phi_2^4$.
For a contraction directed from $X$ to $Y$ the diagonal contractions are $G_{\rm d}(X-Y)$ and the $12$ and $21$ contractions are $+G_{\rm a}(X-Y)$ and $-G_{\rm a}(X-Y)$, respectively.

For the basketball topology every field at $X$ must be contracted with a field at $Y$. We denote this restriction by a subscript ${\rm B}$. The contractions involving the pure monomials are
\begin{align}
\langle \phi_1^4(X)\phi_1^4(Y)\rangle_{\rm B}&=24G_{\rm d}^4,
&\langle \phi_2^4(X)\phi_2^4(Y)\rangle_{\rm B}&=24G_{\rm d}^4,
\label{eq:appA-AA}\\[2pt]
\langle \phi_1^4(X)\phi_2^4(Y)\rangle_{\rm B}&=24G_{\rm a}^4,
&\langle \phi_2^4(X)\phi_1^4(Y)\rangle_{\rm B}&=24G_{\rm a}^4.
\label{eq:appA-AC}
\end{align}
The classes containing one factor $2\phi_1^2\phi_2^2$ give
\begin{align}
\langle \phi_1^4(X)[2\phi_1^2\phi_2^2](Y)\rangle_{\rm B}&=48G_{\rm d}^2G_{\rm a}^2,
&\langle [2\phi_1^2\phi_2^2](X)\phi_1^4(Y)\rangle_{\rm B}&=48G_{\rm d}^2G_{\rm a}^2,
\label{eq:appA-AB}\\[2pt]
\langle [2\phi_1^2\phi_2^2](X)\phi_2^4(Y)\rangle_{\rm B}&=48G_{\rm d}^2G_{\rm a}^2,
&\langle \phi_2^4(X)[2\phi_1^2\phi_2^2](Y)\rangle_{\rm B}&=48G_{\rm d}^2G_{\rm a}^2.
\label{eq:appA-BC}
\end{align}
Here and below $G_{\rm d}$ and $G_{\rm a}$ without explicit arguments mean $G_{\rm d}(X-Y)$ and $G_{\rm a}(X-Y)$. For the mixed monomial at both vertices, the $24$ bijections divide as $4+4+16$ before restoring the explicit factor $2\times2=4$. The sign in the last class follows from $\langle\phi_2(X)\phi_1(Y)\rangle_0=-G_{\rm a}(X-Y)$, giving
\begin{equation}
\langle [2\phi_1^2\phi_2^2](X)[2\phi_1^2\phi_2^2](Y)\rangle_{\rm B}
=16G_{\rm d}^4+16G_{\rm a}^4-64G_{\rm d}^2G_{\rm a}^2.
\label{eq:appA-BB}
\end{equation}
Combining Eqs.~\eqref{eq:appA-AA}--\eqref{eq:appA-BB},
\begin{align}
\mathcal C_{\rm B}
&=(48+16)G_{\rm d}^4+(48+16)G_{\rm a}^4
 +(4\times48-64)G_{\rm d}^2G_{\rm a}^2\nonumber\\
&=64G_{\rm d}^4+64G_{\rm a}^4+128G_{\rm d}^2G_{\rm a}^2.
\label{eq:appA-complete-wick}
\end{align}
Therefore
\begin{equation}
\mathcal C_{\rm B}
=64\left(G_{\rm d}^4+2G_{\rm d}^2G_{\rm a}^2+G_{\rm a}^4\right)
=64\left(G_{\rm d}^2+G_{\rm a}^2\right)^2.
\label{eq:appA-64}
\end{equation}
This yields Eq.~\eqref{eq:wicksum} and the coefficient in Eq.~\eqref{eq:master}.

\section{Cancellation of the quartic occupation term}
\label{app:mixed_derivation}

Each mixed propagator is linear in the occupation numbers. Their product can therefore contain a fourth-degree term before integration over imaginary time. To see why this term drops out after the time integration, we use the weight $w_c(\sigma;E)$ defined in Eq.~\eqref{eq:wdef}.  The KMS identity in Eq.~\eqref{eq:KMS} gives
\begin{equation}
\ee^{\beta\mathcal E_{\boldsymbol\sigma}}
\prod_{i=1}^4w_{c_i}(\sigma_i;E_i)
=\prod_{i=1}^4w_{-c_i}(-\sigma_i;E_i),
\end{equation}
and therefore
\begin{align}
&\left(\ee^{\beta\mathcal E_{\boldsymbol\sigma}}-1\right)
\prod_{i=1}^4w_{c_i}(\sigma_i;E_i)\nonumber\\
&\qquad=
\prod_{i=1}^4w_{-c_i}(-\sigma_i;E_i)
-\prod_{i=1}^4w_{c_i}(\sigma_i;E_i).
\label{eq:appKMSdifference}
\end{align}
For fixed signs, set $x_i=n_B(E_i-\sigma_i c_i\mu)$. Since
\begin{equation}
n_B\!\left(E_i-(-\sigma_i)(-c_i)\mu\right)=n_B(E_i-\sigma_i c_i\mu)=x_i,
\end{equation}
Eq.~\eqref{eq:appKMSdifference} becomes
\begin{equation}
\prod_{i=1}^4\left(\delta_{\sigma_i,+1}+x_i\right)
-\prod_{i=1}^4\left(\delta_{\sigma_i,-1}+x_i\right).
\label{eq:appPolynomial}
\end{equation}
The quartic thermal monomial is identical in the two products and cancels exactly,
\begin{equation}
x_1x_2x_3x_4-x_1x_2x_3x_4=0.
\end{equation}
For example, for $(\sigma_1,\sigma_2,\sigma_3,\sigma_4)=(+,+,-,-)$,
\begin{align}
&(1+x_1)(1+x_2)x_3x_4-x_1x_2(1+x_3)(1+x_4)\nonumber\\
&=x_3x_4-x_1x_2+x_1x_3x_4+x_2x_3x_4-x_1x_2x_3-x_1x_2x_4.
\end{align}
There is no term proportional to four Bose--Einstein distributions. Expanding Eq.~\eqref{eq:appPolynomial} according to the remaining powers of the $x_i$ gives precisely Eqs.~\eqref{eq:B0explicit}--\eqref{eq:B3explicit}. This proves directly in the Euclidean mixed representation that no independent four-cut delta contribution survives.

Let $\bb_j$ denote the sum over all choices of $j$ thermal lines. The term with no occupation factors is
\begin{equation}
\bb_0=\int_{\mathbf k_1}\int_{\mathbf k_2}\int_{\mathbf k_3}
\frac{1}{8E_1E_2E_3E_4}
\frac{1}{E_1+E_2+E_3+E_4}.
\label{eq:B0explicit}
\end{equation}
The one-thermal term is
\begin{equation}
\begin{aligned}
\bb_1=&\int_{\mathbf k_1}\int_{\mathbf k_2}\int_{\mathbf k_3}
\frac{1}{16E_1E_2E_3E_4}
\sum_{i=1}^4\sum_{\sigma=\pm1}n_B(E_i-\sigma c_i\mu)\\
&\times\left[
\frac{1}{\sigma E_i+\sum_{j\ne i}E_j}
-\frac{1}{\sigma E_i-\sum_{j\ne i}E_j}
\right].
\end{aligned}
\label{eq:B1explicit}
\end{equation}
The two-thermal term is
\begin{equation}
\begin{aligned}
\bb_2=&\int_{\mathbf k_1}\int_{\mathbf k_2}\int_{\mathbf k_3}
\frac{1}{16E_1E_2E_3E_4}
\sum_{1\le i<j\le4}\sum_{\sigma_i,\sigma_j=\pm1}
n_B(E_i-\sigma_i c_i\mu)n_B(E_j-\sigma_j c_j\mu)\\
&\times\left[
\frac{1}{\sigma_iE_i+\sigma_jE_j+\sum_{\ell\notin\{i,j\}}E_\ell}
-\frac{1}{\sigma_iE_i+\sigma_jE_j-\sum_{\ell\notin\{i,j\}}E_\ell}
\right].
\end{aligned}
\label{eq:B2explicit}
\end{equation}
Finally, the three-thermal term is
\begin{equation}
\begin{aligned}
\bb_3=&\int_{\mathbf k_1}\int_{\mathbf k_2}\int_{\mathbf k_3}
\frac{1}{16E_1E_2E_3E_4}\nonumber\\
&\times\sum_{1\le i<j<\ell\le4}
\sum_{\sigma_i,\sigma_j,\sigma_\ell=\pm1}
 n_B(E_i-\sigma_i c_i\mu)n_B(E_j-\sigma_j c_j\mu)\nonumber\\
&\times n_B(E_\ell-\sigma_\ell c_\ell\mu)\left[
\frac{1}{\sigma_iE_i+\sigma_jE_j+\sigma_\ell E_\ell+E_{\rm rem}}\right.\nonumber\\
&\hspace{31mm}\left.-\frac{1}{\sigma_iE_i+\sigma_jE_j+\sigma_\ell E_\ell-E_{\rm rem}}
\right].
\end{aligned}
\label{eq:B3explicit}
\end{equation}
Here $E_{\rm rem}$ is the energy of the fourth line, the line outside the selected triplet $i,j,\ell$.

\section{Vacuum basketball in coordinate space}
\label{app:vacuum}

The sector with no thermal lines fixes the vacuum normalization of the basketball. In coordinate space all four propagators depend on the same separation, so the three-loop vacuum integral reduces to a single radial integral.

At zero temperature the full Euclidean dimension is $d=4-2\epsilon$. Let $R=|X|$ denote the Euclidean separation. The massive canonical vacuum coordinate-space propagator, defined without the dimensional-regularization scale factor in its Fourier measure, is
\begin{equation}
G_{\rm vac}(R)=
\frac{1}{(2\pi)^{2-\epsilon}}\left(\frac{m}{R}\right)^{1-\epsilon}K_{1-\epsilon}(m R).
\end{equation}
Here $K_\nu$ is the modified Bessel function of the second kind. Momentum conservation converts the zero-temperature basketball into 
$\left(\frac{\ee^{\gamma_E}\overline M^2}{4\pi}\right)^{3\epsilon}\int\dd^dR\,G_{\rm vac}(R)^4$, consistently with Eq.~\eqref{eq:master}.  With $t=m R/2$,
\begin{equation}
\bb_0=\frac{m^4}{(4\pi)^6}
\left(\frac{\ee^{\gamma_E}\overline M^2}{m^2}\right)^{3\epsilon}
\frac{32}{\Gamma(2-\epsilon)}\int_0^\infty\dd t\,t^{-1+2\epsilon}K_{1-\epsilon}(2t)^4.
\end{equation}
Here $\Gamma$ is the Euler gamma function.  The ultraviolet poles come from the endpoint $t\to0$, where the Bessel function has the expansion
\begin{equation}
\begin{aligned}
K_{1-\epsilon}(2t)={}&\frac{\Gamma(1-\epsilon)}{2}t^{-1+\epsilon}\\
&+\frac{\Gamma(1-\epsilon)\Gamma(\epsilon)}{2}
\sum_{j=0}^{\infty}\Bigg[
\frac{t^{2j+1+\epsilon}}{(j+1)!\Gamma(j+1+\epsilon)}\\
&\hspace{28mm}
-\frac{t^{2j+1-\epsilon}}{j!\Gamma(j+2-\epsilon)}\Bigg].
\end{aligned}
\label{eq:Ksmallt}
\end{equation}
Inserting Eq.~\eqref{eq:Ksmallt} into the radial integrand shows explicitly that the poles arise from the terms proportional to
\begin{equation}
t^{-5+6\epsilon},\quad t^{-3+6\epsilon},\quad t^{-3+4\epsilon},\quad
t^{-1+6\epsilon},\quad t^{-1+4\epsilon},\quad t^{-1+2\epsilon}.
\label{eq:B0singpowers}
\end{equation}
We isolate the singular terms by writing
\begin{equation}
\int_0^\infty\!\dd t\,F_\epsilon(t)=
\int_0^\infty\!\dd t\,[F_\epsilon(t)-F_\epsilon^{\rm sub}(t)]
+\int_0^\infty\!\dd t\,F_\epsilon^{\rm sub}(t),
\label{eq:B0subtract}
\end{equation}
where $F_\epsilon(t)=t^{-1+2\epsilon}K_{1-\epsilon}(2t)^4$ and $F_\epsilon^{\rm sub}$ contains just enough of the small-$t$ series, multiplied by exponentially decaying convergence factors, to reproduce all ultraviolet singularities.  The first integral in Eq.~\eqref{eq:B0subtract} is finite at $\epsilon=0$, whereas the second can be integrated analytically in terms of gamma functions.  ABS evaluate the subtracted radial integral and obtain the coefficient in Eq.~\eqref{eq:B0}~\cite{Andersen:2000zn}. The same coefficient applies here because the vacuum integral is independent of $\mu$ for $|\mu|<m$.

\section{Radial reduction of the thermal kernels}
\label{app:radial}

The expressions in Sec.~\ref{sec:cutsectors} are written in terms of momentum magnitudes. Here we derive them from the cut integrals, carrying the charge assignments through the angular integrations that give $K_2^{\rm ch}$ and $K_3^{\rm ch}$.

\subsection{One thermal line}

Putting a single thermal line on shell leaves a vacuum sunset with a fixed external invariant. Choosing line 1 in Eq.~\eqref{eq:B1explicit} gives

\begin{equation}
\begin{aligned}
\bb_1 =&
\int_{\mathbf k_1}\sum_{\sigma=\pm1}
\frac{n_B(E_1-\sigma c_1\mu)}{2E_1}
\underbrace{
\int_{\mathbf k_2,\mathbf k_3}
\frac{1}{4E_2E_3E_4}
\frac{E_2+E_3+E_4}
{(E_2+E_3+E_4)^2-\sigma^2 E_1^2}
}_{I_{\mathrm{sun}}(-m^2)}
\\
&+\text{three analogous contributions obtained by relabeling
the cut line}.
\end{aligned}
\end{equation}
The integral indicated by the underbrace is the zero-temperature
sunset integral after integration over the two internal
energies. Its external momentum is
$P=(i\sigma E_1,\mathbf k_1)$, so that $P^2=-m^2$ for both
$\sigma=\pm1$. Since the vacuum integral depends only on $P^2$,
it is independent of $\mathbf k_1$ and $\sigma$ on shell.
The sum over all four lines gives Eq.~\eqref{eq:B1factorized}.

\subsection{Two thermal lines}

With two thermal lines selected, the two remaining propagators form a zero-temperature bubble.  Let the selected lines have charges $c,d=\pm1$ and on-shell energy signs $\sigma,\tau=\pm1$.  The corresponding contribution is obtained by evaluating the bubble at the momentum carried by those two cut lines,
\begin{align}
\bb_2^{cd}=&\sum_{\sigma,\tau=\pm1}
\int_{\mathbf k_1}\frac{n_B(E_1-\sigma c\mu)}{2E_1}
\int_{\mathbf k_2}\frac{n_B(E_2-\tau d\mu)}{2E_2}\nonumber\\
&\times {\rm Re}\,I_{\rm bub}\!\left(-\left[(\sigma E_1+\tau E_2)^2
-|\mathbf k_1+\mathbf k_2|^2\right]-\ii0\right).
\label{eq:B2pair}
\end{align}
All dependence on the uncut lines is now contained in a vacuum two-point function.

For a Euclidean external momentum $L$, the bubble is
\begin{equation}
I_{\rm bub}(L^2)=\int_Q\frac{1}{(Q^2+m^2)[(Q+L)^2+m^2]}.
\label{eq:bubbledef}
\end{equation}
Combining the denominators with a Feynman parameter and translating the loop momentum gives
\begin{equation}
I_{\rm bub}(L^2)=\int_0^1\!\dd x\int_Q
\frac{1}{[Q^2+m^2+x(1-x)L^2]^2}.
\label{eq:bubbleFeynman}
\end{equation}
The dimensionally regulated $Q$ integral then yields
\begin{equation}
I_{\rm bub}(L^2)=\frac{1}{(4\pi)^2}
\left(\frac{\overline M}{m}\right)^{2\epsilon}
\left[\frac1\epsilon-\int_0^1\!\dd x\,
\ln\frac{m^2+x(1-x)L^2}{m^2}\right]+\order(\epsilon),
\label{eq:bubble}
\end{equation}
which is the standard Feynman-parameter reduction used in the neutral calculation~\cite{Andersen:2000zn}.

For two on-shell lines the bubble depends on the signed energy sum and total spatial momentum,
\begin{equation}
E_{\sigma\tau}=\sigma E_1+\tau E_2,
\qquad
\kappa=|\mathbf k_1+\mathbf k_2|.
\label{eq:E2cut}
\end{equation}
Then $L^2=-(E_{\sigma\tau}^2-\kappa^2)-\ii0$, and taking the real part of Eq.~\eqref{eq:bubble} amounts to replacing the logarithm by the logarithm of its absolute value.  If $\theta$ is the angle between $\mathbf k_1$ and $\mathbf k_2$,
\begin{equation}
\kappa^2=k_1^2+k_2^2+2k_1k_2\cos\theta,
\qquad
\dd(\cos\theta)=\frac{\kappa\,\dd\kappa}{k_1k_2},
\label{eq:kappa2change}
\end{equation}
so that
\begin{equation}
|k_1-k_2|\leq\kappa\leq k_1+k_2.
\end{equation}
The Feynman-parameter integral followed by the angular average can therefore be written as
\begin{align}
&\int_0^1\!\dd x\left\langle
\ln\left|\frac{m^2-x(1-x)(E_{\sigma\tau}^2-\kappa^2)}{m^2}\right|
\right\rangle_{\theta}\nonumber\\
&\qquad=\frac{1}{2k_1k_2}
\int_{|k_1-k_2|}^{k_1+k_2}\!\dd\kappa\,\kappa
\left[f_2(E_{\sigma\tau},\kappa)-2\right],
\label{eq:f2reduction}
\end{align}
where $\langle\cdots\rangle_\theta\equiv\frac12\int_{-1}^{1}\dd(\cos\theta)(\cdots)$ and
\begin{equation}
f_2(E,\kappa)=
\begin{cases}
\begin{aligned}
&\sqrt{\frac{E^2-4m^2-\kappa^2}{E^2-\kappa^2}}\\[-2pt]
&\quad{}\times\ln\left|\frac{\sqrt{E^2-\kappa^2}+\sqrt{E^2-4m^2-\kappa^2}}
{\sqrt{E^2-\kappa^2}-\sqrt{E^2-4m^2-\kappa^2}}\right|,
\end{aligned}
&\kappa^2<E^2-4m^2,\\[8pt]
\begin{aligned}
&2\sqrt{\frac{4m^2+\kappa^2-E^2}{E^2-\kappa^2}}\\[-2pt]
&\quad{}\times\arctan\sqrt{\frac{E^2-\kappa^2}{4m^2+\kappa^2-E^2}},
\end{aligned}
&E^2-4m^2<\kappa^2<E^2,\\[8pt]
\begin{aligned}
&\sqrt{\frac{4m^2+\kappa^2-E^2}{\kappa^2-E^2}}\\[-2pt]
&\quad{}\times\ln\left|\frac{\sqrt{4m^2+\kappa^2-E^2}+\sqrt{\kappa^2-E^2}}
{\sqrt{4m^2+\kappa^2-E^2}-\sqrt{\kappa^2-E^2}}\right|,
\end{aligned}
&E^2<\kappa^2.
\end{cases}
\label{eq:f2}
\end{equation}
The constant $-2$ in Eq.~\eqref{eq:f2reduction} combines with the $1/\epsilon$ term in Eq.~\eqref{eq:bubble}.  Since that part is independent of the external momentum, the sums over $\sigma$ and $\tau$ factorize.  In particular,
\begin{equation}
\sum_{\sigma=\pm1}n_B(E-\sigma c\mu)
=n_B(E-\mu)+n_B(E+\mu),
\label{eq:signsumcharge}
\end{equation}
independently of $c$.  Thus the pole and the accompanying constant are proportional to $(J_1^{\rm ch})^2$ for every one of the six charge pairs.

The momentum-dependent finite part retains the charge routing.  For a selected pair $(c,d)$ we define
\begin{align}
K_2^{cd}=&-\frac{8}{T^4}
\int_0^\infty\!\dd k_1\,\frac{k_1}{E_1}
\int_0^\infty\!\dd k_2\,\frac{k_2}{E_2}
\int_{|k_1-k_2|}^{k_1+k_2}\!\dd\kappa\,\kappa\nonumber\\
&\times\sum_{\sigma,\tau=\pm1}
 n_B(E_1-\sigma c\mu)n_B(E_2-\tau d\mu)
 f_2(E_{\sigma\tau},\kappa).
\label{eq:K2cd}
\end{align}
The normalization follows from the cut measure $\int \dd^3k\,n_B/(2E(2\pi)^3)$: after the angular average, each radial measure is $k^2\dd k/(4\pi^2 E)$. Including the bubble factor $1/(4\pi)^2$ and the angular Jacobian $1/(2k_1k_2)$ in Eq.~\eqref{eq:f2reduction} gives $1/(512\pi^6)=8/(4\pi)^6$ multiplying the radial integral of $-f_2$. Extracting $T^4/(4\pi)^6$ yields the factor $8/T^4$ in Eq.~\eqref{eq:K2cd}, which uses the full radial quadrant.  In the neutral limit, the four sign choices pair under $(\sigma,\tau)\to(-\sigma,-\tau)$ and Eq.~\eqref{eq:K2cd} becomes the ordered-domain normalization of ABS.

\subsection{Three thermal lines}

With three thermal lines the phase-space integral is ultraviolet finite. The fourth propagator contains the only principal-value denominator. For thermal momenta $\mathbf k_1,\mathbf k_2,\mathbf k_3$ its energy satisfies
\begin{equation}
E_{\rm rem}^2=m^2+|\mathbf k_1+\mathbf k_2+\mathbf k_3|^2.
\end{equation}
Using
\begin{equation}
\frac{1}{E+E_{\rm rem}}-\frac{1}{E-E_{\rm rem}}
=-\frac{2E_{\rm rem}}{E^2-E_{\rm rem}^2},
\label{eq:B3denid}
\end{equation}
Eq.~\eqref{eq:B3explicit} for a fixed charge triplet $(c_1,c_2,c_3)$ becomes
\begin{align}
\bb_3^{c_1c_2c_3}=&\sum_{\sigma,\tau,\upsilon=\pm1}
\int\frac{\dd^3k_1}{(2\pi)^3}\frac{n_B(E_1-\sigma c_1\mu)}{2E_1}
\int\frac{\dd^3k_2}{(2\pi)^3}\frac{n_B(E_2-\tau c_2\mu)}{2E_2}\nonumber\\
&\times\int\frac{\dd^3k_3}{(2\pi)^3}\frac{n_B(E_3-\upsilon c_3\mu)}{2E_3}
\,\mathcal P\frac{-1}{E_{\sigma\tau\upsilon}^2-\kappa^2-m^2},
\label{eq:B3PV}
\end{align}
where
\begin{equation}
E_{\sigma\tau\upsilon}=\sigma E_1+\tau E_2+\upsilon E_3,
\qquad
\kappa=|\mathbf k_1+\mathbf k_2+\mathbf k_3|,
\label{eq:E3cut}
\end{equation}
and $\mathcal P$ denotes the symmetric principal value.  Equation~\eqref{eq:B3PV} is the finite-density analogue of the three-cut representation of ABS, but here it has been obtained from the Euclidean mixed representation after the term quartic in the occupations has canceled.

At nonzero chemical potential the Bose weights are not symmetric under arbitrary permutations unless the charge placements are symmetrized first.  For the two possible charge multisets, define
\begin{align}
W_{++-}^{\sigma\tau\upsilon}(k_1,k_2,k_3)&=\frac13\Big[
 n_B(E_1-\sigma\mu)n_B(E_2-\tau\mu)n_B(E_3+\upsilon\mu)\nonumber\\
&\quad+n_B(E_1-\sigma\mu)n_B(E_2+\tau\mu)n_B(E_3-\upsilon\mu)\nonumber\\
&\quad+n_B(E_1+\sigma\mu)n_B(E_2-\tau\mu)n_B(E_3-\upsilon\mu)\Big],
\label{eq:Wppm}\\
W_{+--}^{\sigma\tau\upsilon}(k_1,k_2,k_3)&=\frac13\Big[
 n_B(E_1-\sigma\mu)n_B(E_2+\tau\mu)n_B(E_3+\upsilon\mu)\nonumber\\
&\quad+n_B(E_1+\sigma\mu)n_B(E_2-\tau\mu)n_B(E_3+\upsilon\mu)\nonumber\\
&\quad+n_B(E_1+\sigma\mu)n_B(E_2+\tau\mu)n_B(E_3-\upsilon\mu)\Big].
\label{eq:Wpmm}
\end{align}
These weights are symmetric under simultaneous permutations of the labelled cut lines, which permits us to restrict the radial domain to
\begin{equation}
k_1>k_2>k_3>0
\label{eq:ordered3}
\end{equation}
and multiply by $3!$.

For this ordered domain, the remaining angular average can be reduced to one integration over $\kappa$.  For any function $F(\kappa)$,
\begin{equation}
\left\langle F(|\mathbf k_1+\mathbf k_2+\mathbf k_3|)\right\rangle
=\frac{1}{4k_1k_2k_3}\int_0^{k_1+k_2+k_3}\!\dd\kappa\,\kappa\,
\rho_3(k_1,k_2,k_3;\kappa)F(\kappa),
\label{eq:angular3}
\end{equation}
where the angular brackets denote the normalized average over the three spatial directions and
\begin{equation}
\rho_3(k_1,k_2,k_3;\kappa)=
\begin{cases}
2\kappa\,\Theta(k_2+k_3-k_1),&0<\kappa<|k_1-k_2-k_3|,\\
\kappa+k_2+k_3-k_1,&|k_1-k_2-k_3|<\kappa<k_1+k_3-k_2,\\
2k_3,&k_1+k_3-k_2<\kappa<k_1+k_2-k_3,\\
k_1+k_2+k_3-\kappa,&k_1+k_2-k_3<\kappa<k_1+k_2+k_3.
\end{cases}
\label{eq:rho3}
\end{equation}
Here $\Theta$ is the Heaviside step function.  This angular identity is the same geometric reduction used in the neutral basketball~\cite{Andersen:2000zn}.

The $\kappa$ integral can now be done analytically on each interval of Eq.~\eqref{eq:rho3}.  A convenient primitive is
\begin{equation}
f_3(E,\kappa)=
\begin{cases}
\displaystyle \kappa\ln\frac{m^2-E^2+\kappa^2}{m^2}
+2\sqrt{m^2-E^2}\arctan\frac{\kappa}{\sqrt{m^2-E^2}},&E^2<m^2,\\[8pt]
\displaystyle \kappa\ln\left|\frac{E^2-m^2-\kappa^2}{m^2}\right|
+\sqrt{E^2-m^2}\ln\left|\frac{\sqrt{E^2-m^2}+\kappa}
{\sqrt{E^2-m^2}-\kappa}\right|,&E^2>m^2,
\end{cases}
\label{eq:f3}
\end{equation}
which satisfies
\begin{equation}
\frac{\partial f_3(E,\kappa)}{\partial\kappa}
=2+\ln\left|\frac{m^2-E^2+\kappa^2}{m^2}\right|.
\label{eq:f3derivative}
\end{equation}
Performing the piecewise principal-value integral gives the compact identity
\begin{align}
&\mathcal P\int_0^{k_1+k_2+k_3}\!\dd\kappa\,
\kappa\,\rho_3(k_1,k_2,k_3;\kappa)
\frac{-1}{E^2-\kappa^2-m^2}\nonumber\\
&\qquad=\frac12\mathcal F_3(E;k_1,k_2,k_3),
\label{eq:F3fromangular}
\end{align}
with
\begin{align}
\mathcal F_3(E;k_1,k_2,k_3)=&f_3(E,k_1+k_2+k_3)-f_3(E,k_1+k_2-k_3)\nonumber\\
&-f_3(E,k_1-k_2+k_3)+f_3(E,k_1-k_2-k_3).
\label{eq:F3}
\end{align}
The four terms are the boundary values at the changes of slope of the angular weight $\rho_3$.

Substituting Eq.~\eqref{eq:F3fromangular} into Eq.~\eqref{eq:B3PV}, using the ordered radial domain and the symmetrized charge weights, gives
\begin{align}
K_3^{++-}=&\frac{48}{T^4}\int_0^\infty\!\dd k_1\,\frac{k_1}{E_1}
\int_0^{k_1}\!\dd k_2\,\frac{k_2}{E_2}
\int_0^{k_2}\!\dd k_3\,\frac{k_3}{E_3}\nonumber\\
&\times\sum_{\sigma,\tau,\upsilon=\pm1}
W_{++-}^{\sigma\tau\upsilon}(k_1,k_2,k_3)
\mathcal F_3(E_{\sigma\tau\upsilon};k_1,k_2,k_3),
\label{eq:K3ppm}\\
K_3^{+--}=&\frac{48}{T^4}\int_0^\infty\!\dd k_1\,\frac{k_1}{E_1}
\int_0^{k_1}\!\dd k_2\,\frac{k_2}{E_2}
\int_0^{k_2}\!\dd k_3\,\frac{k_3}{E_3}\nonumber\\
&\times\sum_{\sigma,\tau,\upsilon=\pm1}
W_{+--}^{\sigma\tau\upsilon}(k_1,k_2,k_3)
\mathcal F_3(E_{\sigma\tau\upsilon};k_1,k_2,k_3).
\label{eq:K3pmm}
\end{align}
For the three-line normalization, the three radial measures supply $1/(4\pi^2)^3$, the angular average supplies $1/(4k_1k_2k_3)$ in Eq.~\eqref{eq:angular3}, and Eq.~\eqref{eq:F3fromangular} supplies $1/2$ multiplying $\mathcal F_3$. The ordered domain then gives $3!/(512\pi^6)=48/(4\pi)^6$. Extracting $T^4/(4\pi)^6$ yields the factor $48/T^4$ in Eqs.~\eqref{eq:K3ppm} and~\eqref{eq:K3pmm}. Since $\mathcal F_3$ has mass dimension one, the kernels are dimensionless. There are two triplets of type $++-$ and two of type $+--$ among the four possible choices of the uncut line.  Hence
\begin{equation}
K_3^{\rm ch}=\frac12\left(K_3^{++-}+K_3^{+--}\right),
\label{eq:K3avg}
\end{equation}
This charge average gives Eq.~\eqref{eq:rad3main} when written in terms of $W_{123}$.

\section{Numerical integration and checks of the asymptotic expansion}
\label{app:numbers}

We evaluate the kernels over a range of $m/T$ and resolve the smaller charge-dependent correction to $K_3^{\rm ch}$ by integrating the charged and neutral kernels at common quadrature points.

For Table~\ref{tab:kernels}, $J_1^{\rm ch}$ is evaluated by adaptive quadrature. The charged $K_2^{\rm ch}$ also reduces to one-dimensional integrals using the two angular primitives in \appref{app:thermalasym}. In the notation of Eq.~\eqref{eq:K2neutralangularclosed}, their sum gives the displayed angular identity, while their difference is
\[
\int_{-1}^1\!\dd c_\theta\,[f(v_+)-f(v_-)]
=-\frac{4x^2}{pk}\operatorname{arsinh}\frac{p}{x}
\operatorname{arsinh}\frac{k}{x}.
\]
Indeed, the difference of the two definite integrals contains the change in $F_++F_-=-8t^2$, and $t_+^2-t_-^2=uw$. Hence the term proportional to $a_1a_2$ is Eq.~\eqref{eq:K2neutralexact} with the neutral Bose weights replaced by $a_i$, and the term proportional to $b_1b_2$ contributes
\[
-\frac{64x^2}{3}\left[
\int_0^\infty\!\dd p\,\frac{p}{e_p}
\operatorname{arsinh}\frac{p}{x}\,b(p)\right]^2,
\]
where $b(p)=[n_B(T e_p-\mu)-n_B(T e_p+\mu)]/2$. All three radial moments are evaluated by adaptive quadrature without a temperature expansion.

For $K_3^{\rm ch}$ in Table~\ref{tab:kernels} and the coefficients in Table~\ref{tab:pressure}, we use twelve independent scrambled Sobol sequences of $2^{22}$ points for each of the two ordered-domain parametrizations described below. The upper cutoff $k_1=45T$ lies in the Boltzmann tail. For $E^2>m^2$ a numerically convenient expression for $f_3$ is $\sum_{\pm}(\kappa\pm h)\ln(|\kappa\pm h|/m)$ with $h=\sqrt{E^2-m^2}$ and $0\ln0=0$. It extends continuously to $E^2=m^2$. The quoted uncertainties cover the estimated standard errors of both parametrizations, their differences and, for the susceptibility, the finite-difference step-size variation. 

As a check before spatial integration, set $m=T=1$, $\mu=1/2$, and take the three independent momenta along orthogonal axes with lengths $0.3,0.7,1.1$. Direct integration over $\tau$ in Eq.~\eqref{eq:mixedbasket} gives $0.1965419053883$ for the integrand with the spatial measures stripped off, in units of $m^{-5}$. Summing Eqs.~\eqref{eq:B0explicit}--\eqref{eq:B3explicit} gives the same value.

For the temperature scans we evaluate Eq.~\eqref{eq:rad3main} by quasi-Monte Carlo integration in Mathematica. We allow up to $2^{18}$ points per integral in Figs.~\ref{fig:k3} and~\ref{fig:pressureorders} and $2^{16}$ in Fig.~\ref{fig:chiorders}. The points in Fig.~\ref{fig:k3}\subref{fig:k3density} use the charged and neutral values from panel~(a) at the seven smallest values of $m/T$. For Fig.~\ref{fig:chiorders} we use a five-point stencil with step $\Delta(\mu/m)=0.004$ at fixed $T$ and $m$.

As an independent check of Eq.~\eqref{eq:K3chargedhighT}, we evaluate Eq.~\eqref{eq:rad3main} on its ordered domain with twelve independent scrambled Sobol sequences of $2^{21}$ points each. We work with dimensionless momenta $p_i=k_i/T$ and use
\begin{align}
p_1&=x\sinh[u_1\operatorname{arsinh}(45/x)],\nonumber\\
p_2&=x\sinh[u_2\operatorname{arsinh}(p_1/x)],\nonumber\\
p_3&=x\sinh[u_3\operatorname{arsinh}(p_2/x)],
\end{align}
where $0<u_i<1$. The charge-averaged weight $W_{123}$ in Eq.~\eqref{eq:rad3main} and all eight energy signs are retained. A second parametrization, exponential in the largest momentum, linear in the middle-to-largest momentum ratio and hyperbolic in the smallest momentum, provides an independent convergence check with $2^{20}$ points per scramble.

At small $x$ we reduce the variance of the full kernel by using the massless integral at the same dimensionless integration points as a control variate, adding its known exact value $K_{30}$ from Eq.~\eqref{eq:k3limit}. The massless reference uses the same momentum mapping, including its Jacobian, with only the thermal energies, weights and angular function evaluated at zero mass and chemical potential. This is only a numerical variance reduction, independent of the matching of thermal sectors in \appref{app:threehighT}. For the density difference the charged and neutral integrals likewise use common points. Errors are estimated from the independent scramble means.

For example, at $x=10^{-6}$ the resulting full kernels are
\begin{equation}
\begin{array}{c|cc}
|r| & K_3^{\rm ch}\text{ (numerical)} & K_3^{\rm ch}\text{ (Eq.~\eqref{eq:K3chargedhighT})} \\
\hline
0   &453.49573435(36)&453.49573422\\
0.5 &453.49817853(36)&453.49817841\\
0.8 &453.50314187(37)&453.50314178
\end{array}
\label{eq:K3numcheck}
\end{equation}
The parentheses denote the standard error in the last displayed digits. The agreement tests the first-order expansion at finite $x$, including its finite charge-dependent coefficient. We also evaluate the difference in Eq.~\eqref{eq:DeltaK3scaled} at the seven points $x=0.0004,0.0008,0.0016,0.002,0.0032,0.0064,0.01$ for $|r|=0.5,0.8$ as a cross-check of Fig.~\ref{fig:k3}\subref{fig:k3density}. At finite $x$ the residual includes the asymptotic truncation error, rather than just numerical sampling error. 

\section{Thermal asymptotics}
\label{app:thermalasym}

The limiting forms of the kernels follow from different momentum regions. We first separate hard and soft momenta in the two-thermal sector and determine its neutral expansion analytically. We then evaluate the complete basketball through first order in $m/T$ and match it to the thermal decomposition to obtain $K_3^{\rm ch}$. Finally, we turn to the nonrelativistic momenta that dominate the dilute limit.

\subsection{Hard and soft momenta in the two-thermal kernel}

The small-$m/T$ expansion of the integrand in Eq.~\eqref{eq:K2cd} is nonuniform in the two radial momenta.  The terms linear in $m/T$ receive contributions from the regions in which one thermal momentum is soft, of order $m$, while the other is hard, of order $T$.  Consider first $k_1=mz$ and $k_2=Ty$, where $z$ and $y$ are dimensionless integration variables of order unity.  Then
\begin{equation}
E_1=m\sqrt{1+z^2},\qquad E_2=Ty+\order\!\left(\frac{m^2}{T}\right),
\label{eq:K2softHardE}
\end{equation}
and the soft Bose factor satisfies
\begin{equation}
n_B(E_1-\sigma c\mu)
=\frac{T}{m}\frac{1}{\sqrt{1+z^2}-\sigma c\mu/m}-\frac12
+\order\!\left(\frac{m}{T}\right).
\label{eq:K2softBose}
\end{equation}
The hard Bose factor is $n_B(E_2-\tau d\mu)=n_B(Ty)+\order(m/T)$.  Using the angular variable of Eq.~\eqref{eq:kappa2change}, the invariant entering the bubble is
\begin{align}
(\sigma E_1+\tau E_2)^2-\kappa^2
=&2mTy\left[\sigma\tau\sqrt{1+z^2}-z\cos\theta\right]
+\order(m^2).
\label{eq:K2softHardInvariant}
\end{align}
Inserting Eq.~\eqref{eq:K2softHardInvariant} into the Feynman-parameter form in Eq.~\eqref{eq:bubble} and using
\begin{equation}
\int_0^1\!\dd x\,\ln[x(1-x)]=-2
\label{eq:K2Feynmanconstant}
\end{equation}
shows explicitly that the constant $-2$ in Eq.~\eqref{eq:f2reduction} cancels the corresponding Feynman-parameter contribution.  The remaining angular integral is
\begin{align}
\int_{-1}^{1}\!\dd(\cos\theta)\,
\ln\left|\sigma\tau\sqrt{1+z^2}-z\cos\theta\right|
=&2\frac{\sqrt{1+z^2}}{z}\operatorname{arsinh}z-2.
\label{eq:K2angularhighT}
\end{align}
Consequently the soft--hard part of the finite bubble kernel contains
\begin{equation}
2\left[\ln\frac{2Ty}{m}
+\frac{\sqrt{1+z^2}}{z}\operatorname{arsinh}z-1\right].
\label{eq:K2softHardkernel}
\end{equation}

We isolate the finite-density correction by subtracting the neutral integrand.  After the sums over the on-shell signs and over the three charge routings in Eq.~\eqref{eq:K2avg}, the difference between finite $\mu$ and $\mu=0$ at order $m/T$ is
\begin{align}
&K_2^{\rm ch}(T,\mu;m)-K_2^{\rm ch}(T,0;m)\nonumber\\
&=-128\frac{m}{T}
\int_0^\infty\!\dd y\,\frac{y}{\ee^y-1}
\int_0^\infty\!\dd z\,
\left[\frac{z^2}{z^2+1-\mu^2/m^2}-\frac{z^2}{z^2+1}\right]\nonumber\\
&\qquad\times
\left[\ln\frac{2Ty}{m}
+\frac{\sqrt{1+z^2}}{z}\operatorname{arsinh}z-1\right]
+\order\!(x^2\ln(1/x)).
\label{eq:DeltaK2highTintegral}
\end{align}
The factor $128$ includes the two equivalent soft--hard and hard--soft regions.  The subtraction in square brackets makes the $z$ integral convergent and removes the overlap with the hard--hard region.

All integrals required in Eq.~\eqref{eq:DeltaK2highTintegral} can be performed explicitly.  The hard integrals are
\begin{equation}
\int_0^\infty\!\dd y\,\frac{y}{\ee^y-1}=\frac{\pi^2}{6},
\label{eq:K2hardI0}
\end{equation}
\begin{equation}
\int_0^\infty\!\dd y\,\frac{y\ln(2y)}{\ee^y-1}
=\frac{\pi^2}{6}\left[\ln2+1-\gamma_E+\frac{\zeta'(2)}{\zeta(2)}\right].
\label{eq:K2hardI1}
\end{equation}
The first soft integral is
\begin{align}
&\int_0^\infty\!\dd z\,
\left[\frac{z^2}{z^2+1-\mu^2/m^2}-\frac{z^2}{z^2+1}\right]\nonumber\\
&=\frac{\pi}{2}\left(1-\sqrt{1-\frac{\mu^2}{m^2}}\right).
\label{eq:K2softI0}
\end{align}
For the term containing $\operatorname{arsinh}z$, set $z=\sinh t$.  The nontrivial part reduces to
\begin{equation}
\frac{\mu^2}{m^2}\int_0^\infty\!\dd t\,
\frac{t\sinh t}{\cosh^2t-\mu^2/m^2}.
\label{eq:K2softI1step}
\end{equation}
After one integration by parts this is proportional to
\begin{equation}
\int_0^\infty\!\dd t\,
\ln\frac{\cosh t+\mu/m}{\cosh t-\mu/m}.
\label{eq:K2logintegral}
\end{equation}
Differentiating Eq.~\eqref{eq:K2logintegral} with respect to $\mu/m$ gives
\begin{equation}
2\int_0^\infty\!\dd t\,
\frac{\cosh t}{\cosh^2t-\mu^2/m^2}
=\frac{\pi}{\sqrt{1-\mu^2/m^2}},
\end{equation}
and the integral vanishes at $\mu=0$.  Therefore
\begin{equation}
\int_0^\infty\!\dd t\,
\ln\frac{\cosh t+\mu/m}{\cosh t-\mu/m}
=\pi\arcsin\frac{\mu}{m}.
\label{eq:K2logclosed}
\end{equation}
Combining Eqs.~\eqref{eq:K2softI0}--\eqref{eq:K2logclosed} gives
\begin{align}
&\int_0^\infty\!\dd z\,
\left[\frac{z^2}{z^2+1-\mu^2/m^2}-\frac{z^2}{z^2+1}\right]
\left[\frac{\sqrt{1+z^2}}{z}\operatorname{arsinh}z-1\right]\nonumber\\
&=\frac{\pi}{2}\left[\frac{\mu}{m}\arcsin\frac{\mu}{m}
-\left(1-\sqrt{1-\frac{\mu^2}{m^2}}\right)\right].
\label{eq:K2softI1}
\end{align}

The hard and soft integrals above determine the charge-dependent correction. In terms of the variables introduced in Sec.~\ref{sec:hight}, they give
\begin{align}
\Delta K_2 &\equiv K_2^{\rm ch}(x,r)-K_2^{\rm ch}(x,0)\nonumber\\
&=\frac{32\pi^3}{3}x\big[(1-q)(\ln x-L_T)
-r\arcsin r\big]+\order\!(x^2\ln(1/x)).
\label{eq:DeltaK2highT}
\end{align}
We next determine the neutral coefficients analytically, including the first mass-dependent term.

At $\mu=0$, write the dimensionless radial momenta as $p=k_1/T$ and $k=k_2/T$, with $e_p=\sqrt{p^2+x^2}$, $e_k=\sqrt{k^2+x^2}$ and $n(e)=[\exp(e)-1]^{-1}$. Changing the angular variable in Eq.~\eqref{eq:K2cd} according to Eq.~\eqref{eq:kappa2change}, the two equal-sign and two opposite-sign contributions give
\begin{align}
K_2^{\rm ch}(x,0)={}&-16\int_0^\infty\!\dd p
\int_0^\infty\!\dd k\,\frac{p^2 k^2}{e_p e_k}n(e_p)n(e_k)
\nonumber\\
&\times\int_{-1}^1\!\dd c_\theta\,
[f(v_+)+f(v_-)],
\label{eq:K2neutralangular}
\end{align}
where $c_\theta=\cos\theta$, and we denote by $f(v)$ the function $f_2(E,\kappa)$ in Eq.~\eqref{eq:f2}, expressed in terms of $v=(E^2-\kappa^2)/m^2$. Here
\begin{equation}
v_\pm=2+\frac{2}{x^2}(\pm e_pe_k-pk c_\theta).
\end{equation}
The same-sign invariant satisfies $v_+\geq4$ and the opposite-sign invariant satisfies $v_-\leq0$. Setting $v=4\cosh^2t$ or $v=-4\sinh^2t$ in Eq.~\eqref{eq:f2} gives, respectively,
\begin{equation}
f(4\cosh^2t)=2t\tanh t,\qquad
f(-4\sinh^2t)=2t\coth t.
\end{equation}
For instance, in the first case the square root is $\tanh t$, and the logarithm is $\ln[(\cosh t+\sinh t)/(\cosh t-\sinh t)]=2t$.

Introduce the rapidities $u=\operatorname{arsinh}(p/x)$ and $w=\operatorname{arsinh}(k/x)$, so that $p=x\sinh u$, $e_p=x\cosh u$, and similarly for $k,w$. At the angular endpoints the variables $t$ are $(u+w)/2$ and $|u-w|/2$. Since $\dd v_\pm/\dd c_\theta=-2pk/x^2$, the angular average can be evaluated by integrating over $v$. The two primitives follow from
\begin{align}
f(4\cosh^2t)\,\dd v&=8t(\cosh2t-1)\,\dd t,\nonumber\\
f(-4\sinh^2t)\,\dd v&=-8t(\cosh2t+1)\,\dd t,
\end{align}
which integrate to
\begin{align}
F_+(t)&=4t\sinh2t-2\cosh2t-4t^2+2,\nonumber\\
F_-(t)&=-4t\sinh2t+2\cosh2t-4t^2-2.
\end{align}
Consequently, with $t_+=(u+w)/2$, $t_-=|u-w|/2$ and
$G(t)=F_+(t)-F_-(t)$, we obtain
\begin{align}
\int_{-1}^1\!\dd c_\theta\,[f(v_+)+f(v_-)]
&=\frac{x^2}{2pk}[G(t_+)-G(t_-)],\nonumber\\
G(t)&=8t\sinh2t-4\cosh2t+4.
\end{align}
Using
\begin{align}
&(u+w)\sinh(u+w)-(u-w)\sinh(u-w)\nonumber\\
&\quad=2w\sinh u\cosh w+2u\cosh u\sinh w,\nonumber\\
&\cosh(u+w)-\cosh(u-w)=2\sinh u\sinh w,
\end{align}
the result simplifies to
\begin{align}
&\int_{-1}^1\!\dd c_\theta\,[f(v_+)+f(v_-)]\nonumber\\
&=4\left[\frac{e_p}{p}\operatorname{arsinh}\frac{p}{x}
+\frac{e_k}{k}\operatorname{arsinh}\frac{k}{x}-1\right].
\label{eq:K2neutralangularclosed}
\end{align}
Thus the two remaining radial integrals factorize. Defining
\begin{align}
I(x)&=\int_0^\infty\!\dd p\,\frac{p^2}{e_p}n(e_p),\nonumber\\
J(x)&=\int_0^\infty\!\dd p\,p\,n(e_p)\operatorname{arsinh}\frac{p}{x},
\end{align}
we obtain the exact neutral identity
\begin{equation}
K_2^{\rm ch}(x,0)=-64[2I(x)J(x)-I(x)^2].
\label{eq:K2neutralexact}
\end{equation}

Changing variables to $e=\sqrt{p^2+x^2}$, so that $p\,\dd p=e\,\dd e$, gives
\begin{align}
I(x)&=\int_x^\infty\!\dd e\,\sqrt{e^2-x^2}\,n(e),\nonumber\\
J(x)&=\int_x^\infty\!\dd e\,e\,n(e)\operatorname{arcosh}(e/x).
\end{align}
The leading terms are
\begin{align}
I_0&=\int_0^\infty\!\dd e\,e\,n(e)=\frac{\pi^2}{6},\nonumber\\
J_0(x)&=\int_0^\infty\!\dd e\,e\,n(e)\ln(2e/x)\nonumber\\
&=\frac{\pi^2}{6}[-\ln x+1+L_T].
\end{align}
Here the logarithmic moment follows by differentiating
$\int_0^\infty \dd e\,e^{a-1}/[\exp(e)-1]=\Gamma(a)\zeta(a)$ at $a=2$, using $\psi(2)=1-\gamma_E$.

For the first correction, set $e=xy$ and $W(e)=e/[\exp(e)-1]$. We find
\begin{align}
\frac{I(x)-I_0}{x}
&=\int_0^\infty\!\dd y\, W(xy)
[\Theta(y-1)\sqrt{1-y^{-2}}-1],\\
\frac{J(x)-J_0(x)}{x}
&=\int_0^\infty\!\dd y\, W(xy)
[\Theta(y-1)\operatorname{arcosh}y-\ln(2y)].
\end{align}
The terms multiplied by $\Theta(y-1)$ are defined only for $y\geq1$.
Both brackets are integrable: they fall as $-1/(2y^2)$ and $-1/(4y^2)$ at large $y$, respectively. Since $0<W(e)\leq1$ and $W(0)=1$, their integrals give the limits at $x=0$. Explicitly,
\begin{align}
\lim_{x\to0}\frac{I-I_0}{x}
&=\lim_{Y\to\infty}
[\sqrt{Y^2-1}-\arccos(1/Y)-Y]\nonumber\\
&=-\frac{\pi}{2},\\
\lim_{x\to0}\frac{J-J_0}{x}
&=\lim_{Y\to\infty}
[Y\operatorname{arcosh}Y-\sqrt{Y^2-1}\nonumber\\
&\hspace{27mm}-Y\ln(2Y)+Y]=0.
\end{align}
The bound $|W(xy)-1|\lesssim\min(xy,1)$ implies an error of order $x^2(1+|\ln x|)$ in each radial integral. We have therefore
\begin{align}
I(x)&=I_0-\frac{\pi}{2}x+\order(x^2(1+|\ln x|)),\nonumber\\
J(x)&=J_0(x)+\order(x^2(1+|\ln x|)).
\end{align}
Substituting in Eq.~\eqref{eq:K2neutralexact},
\begin{align}
K_2^{\rm ch}(x,0)
&=-64(2I_0J_0-I_0^2)+64\pi x(J_0-I_0)\nonumber\\
&\quad+\order(x^2(1+|\ln x|)^2)\nonumber\\
&=\frac{(4\pi)^4}{72}\left[\ln x+\frac12+Z_{-1}-\ln(4\pi)\right]\nonumber\\
&\quad-\frac{32\pi^3}{3}x(\ln x-L_T)
+\order(x^2(1+|\ln x|)^2).
\label{eq:K2neutralhighT}
\end{align}
In the last step, we used the functional equation of the zeta function, which gives $Z_{-1}=\ln(2\pi)-1+\gamma_E-Z_2$.

Combining the analytic neutral expansion with Eq.~\eqref{eq:DeltaK2highT} yields
\begin{align}
K_2^{\rm ch}(x,r)
={}&K_{2,\mathrm{lead}}(x)\nonumber\\
&-\frac{32\pi^3}{3}x
[q(\ln x-L_T)+r\arcsin r]+\order\!(x^2\ln^2 x),
\label{eq:K2asymmatched}\\
K_{2,\mathrm{lead}}(x)
={}&\frac{(4\pi)^4}{72}\left[\ln x+\frac12+Z_{-1}-\ln(4\pi)\right],
\label{eq:K2lead}
\end{align}
in agreement with Eq.~\eqref{eq:K2chargedhighT}. The charged remainder is stated conservatively as $\order\!(x^2\ln^2 x)$ at fixed $|r|<1$.

\subsection{Hard and soft momenta in the three-thermal kernel}
\label{app:threehighT}

We obtain the three-thermal kernel by matching the high-temperature expansion of the complete unrenormalized basketball to the thermal decomposition in Eq.~\eqref{eq:finalB}. This avoids expanding a principal-value denominator at an angular endpoint of Eq.~\eqref{eq:rad3main}. No counterterm diagrams or subtraction of the neutral basketball are involved.

\paragraph{Expansion of the full basketball.}
Introduce $s=\sqrt{m^2-\mu^2}=mq$. For a line of charge $c=\pm1$, Eq.~\eqref{eq:safe} contains the propagator
\begin{align}
D_c(P)&=\frac{1}{P^2+s^2+2\ii c\mu\omega_p},\nonumber\\
P^2&=\omega_p^2+\mathbf p^2,\qquad \omega_p=2\pi n_pT.
\end{align}
For hard momenta, $P\sim T$, expand
\begin{equation}
D_c(P)=\frac1{P^2}-\frac{2\ii c\mu\omega_p}{(P^2)^2}
+\text{terms of relative order }x^2 .
\end{equation}
For a soft momentum, $\omega_p=0$ and $p\sim m$, the propagator is instead $D_c(0,\mathbf p)=1/(p^2+s^2)$, independently of $c$. We expand by momentum regions as in Ref.~\cite{Andersen:2001pa}, with the dimensional-regularization measure of Eq.~\eqref{eq:sumint}. Each expanded integrand is integrated over its full domain; scaleless overlaps vanish in dimensional regularization.

In the all-hard region, the term linear in $\mu$ in the product of the four propagators is odd under simultaneous reversal of the loop frequencies. Consequently, it integrates to zero. The leading term is the massless bosonic basketball
\begin{equation}
H=\sumint_{P,Q,R}\frac{1}{P^2Q^2R^2(P+Q+R)^2}.
\end{equation}
With the measure used here, the known massless sum-integral is~\cite{Arnold:1994eb,Andersen:2001pa}
\begin{align}
H={}&\frac{T^4}{24(4\pi)^2}
\left(\frac{\overline M}{4\pi T}\right)^{6\epsilon}
\bigg[\frac1\epsilon+\frac{91}{15}+8Z_{-1}-2Z_{-3}
+\order(\epsilon)\bigg].
\label{eq:hardbasketHT}
\end{align}

For one soft line, say $P$, its zero frequency supplies a factor $T$, and the other three propagators form the massless sunset. There are four choices of the soft line. The leading contribution is therefore
\begin{align}
\bb_{\text{one soft}}&=4T I_1(s)\mathcal S_0,\nonumber\\
I_1(s)&=\int_{\mathbf p}\frac{1}{p^2+s^2},\qquad
\mathcal S_0=\sumint_{Q,R}\frac1{Q^2R^2(Q+R)^2}.
\end{align}
The bosonic massless sunset vanishes in dimensional regularization~\cite{Arnold:1994eb,Andersen:2001pa}, and hence this region supplies no linear term in $m/T$. For two soft lines, the two remaining propagators carry opposite hard momenta at leading order. Summing over the six choices of the soft pair gives
\begin{equation}
\bb_{\text{two soft}}=6T^2 I_1(s)^2\sumint_R\frac{1}{(R^2)^2}
\end{equation}
at leading order. Since $I_1(s)$ is proportional to $s$ at $\epsilon=0$, this contribution has nominal order $m^2T^2$. Three soft lines necessarily imply that the fourth is soft by momentum conservation.

In the all-soft region, every Matsubara frequency is zero and all four propagators have mass $s$. The contribution is $T^3 I_{\rm B}(s)$, where
\begin{equation}
I_{\rm B}(s)=\int_{\mathbf p,\mathbf k,\mathbf l}
\frac{1}{(p^2+s^2)(k^2+s^2)(l^2+s^2)
[(\mathbf p+\mathbf k+\mathbf l)^2+s^2]}.
\end{equation}
This is the three-dimensional massive basketball. To see explicitly how it scales, let $D=3-2\epsilon$ and define the spatial coordinate-space propagator without the measure factor by
\begin{equation}
G_s(R)=\frac{s^{D/2-1}}{(2\pi)^{D/2}R^{D/2-1}}
K_{D/2-1}(sR).
\end{equation}
The coordinate-space expression is
\begin{equation}
I_{\rm B}(s)=
\left(\frac{\ee^{\gamma_E}\overline M^2}{4\pi}\right)^{3\epsilon}
\frac{2\pi^{D/2}}{\Gamma(D/2)}
\int_0^\infty\!\dd R\,R^{D-1}G_s(R)^4.
\end{equation}
At $D=3$, $G_s(R)=\exp(-sR)/(4\pi R)$; the radial integrand is proportional to $\exp(-4sR)/R^2$. Its short-distance expansion contains both a power divergence and a logarithmic divergence proportional to $s$. Evaluating the integral in $D=3-2\epsilon$ before taking the finite part gives the standard result~\cite{Braaten:1995jr,Andersen:2001pa}
\begin{align}
I_{\rm B}(s)=-\frac{s}{(4\pi)^3}
\left(\frac{\overline M}{2s}\right)^{6\epsilon}
\left[\frac1\epsilon+8-4\ln2+\order(\epsilon)\right].
\label{eq:softbasketHT}
\end{align}
In particular, the full charged result at linear order is obtained with the static mass $s$, not the vacuum mass $m$ inside this spatial integral.

Collecting the four regions and expanding the scale factors through the finite Laurent coefficient yields
\begin{align}
\bb(T,\mu;m)={}&\frac{T^4}{24(4\pi)^2}
\bigg[\frac1\epsilon+6\ln\frac{\overline M}{4\pi T}
+\frac{91}{15}\nonumber\\
&\hspace{25mm}+8Z_{-1}-2Z_{-3}\bigg]\nonumber\\
&-\frac{T^3s}{(4\pi)^3}
\bigg[\frac1\epsilon+6\ln\frac{\overline M}{2s}
+8-4\ln2\bigg]+\mathcal R.
\label{eq:basketHTfull}
\end{align}
Here $\mathcal R$ retains the omitted terms of order $\epsilon$ at fixed $x$ in the displayed hard and soft contributions, and the higher-power terms (starting at nominal order $x^2$, possibly with logarithms and poles). In each Laurent coefficient through $\epsilon^0$, at fixed $|r|<1$ and $\overline M/T$, the remainder is $\order\!(m^2T^2\ln(T/m))$, equivalently $\order\!(x^2\ln(1/x))$ after division by $T^4$. In Eq.~\eqref{eq:basketHTfull} both ultraviolet poles remain explicit, and the neutral hard component has not been subtracted.

\paragraph{Matching to the thermal-cut decomposition.}
At the displayed powers of $x$, $\bb_0$ and $\bb_1$ in Eqs.~\eqref{eq:B0} and \eqref{eq:B1} do not contribute, since they start at nominal orders $m^4$ and $m^2T^2$. Write the momentum-independent part of the two-thermal contribution as $F_{\epsilon}$, so that through $\epsilon^0$
\begin{align}
\bb_2&=F_\epsilon+\frac{6T^4}{(4\pi)^6}K_2^{\rm ch},\qquad
\bb_3=\frac{4T^4}{(4\pi)^6}K_3^{\rm ch},\\
F_\epsilon&=\frac{6}{(4\pi)^2}
\left(\frac{\overline M}{m}\right)^{2\epsilon}
\left(\frac1\epsilon+2\right)A_\epsilon^2,\nonumber\\
A_\epsilon&=\frac{T^2}{(4\pi)^2}
\left(\frac{\overline M}{m}\right)^{2\epsilon}J_1^{\rm ch}.
\label{eq:polepieceHT}
\end{align}
The finite kernels in this equation are evaluated at $\epsilon=0$. The factor $F_\epsilon$ is part of the bare basketball, not a counterterm.

We need the thermal phase-space integral $A_\epsilon$ through $\order(\epsilon)$ because of the pole in $F_\epsilon$. In the normal phase the Matsubara sum gives
\begin{equation}
\sumint_P D_c(P)=
\int_{\mathbf p}\frac{1+n_B(E_p-\mu)+n_B(E_p+\mu)}{2E_p}.
\end{equation}
The regulated vacuum term is of nominal order $m^2$, so it does not contribute at the two retained powers of $x$. At these powers,
\begin{equation}
A_\epsilon=A_h+T I_1(s)+\text{higher powers of }x,
\qquad A_h=\sumint_P\frac{1}{P^2}.
\end{equation}
The zero-frequency integral in $A_h$ is scaleless. Using the gamma integral for the other frequencies gives
\begin{align}
A_h={}&\frac{2T}{(4\pi)^{D/2}}
\left(\frac{\ee^{\gamma_E}\overline M^2}{4\pi}\right)^\epsilon
\Gamma(1-D/2)\nonumber\\
&\times (2\pi T)^{D-2}\zeta(2-D).
\end{align}
For the soft tadpole, the Schwinger representation gives
\begin{align}
I_1(s)&=\left(\frac{\ee^{\gamma_E}\overline M^2}{4\pi}\right)^\epsilon
\int_0^\infty\!\dd a\,
\frac{\ee^{-as^2}}{(4\pi a)^{D/2}}\nonumber\\
&=\frac{s^{D-2}\Gamma(1-D/2)}{(4\pi)^{D/2}}
\left(\frac{\ee^{\gamma_E}\overline M^2}{4\pi}\right)^\epsilon.
\end{align}
Using $\Gamma(-1/2)=-2\sqrt\pi$, $\psi(-1/2)=2-\gamma_E-2\ln2$ and $\zeta(-1)=-1/12$, the two expansions are
\begin{align}
A_h&=\frac{T^2}{12}
\left[1+\epsilon(2+2Z_{-1}+2\ell_h)+\order(\epsilon^2)\right],\nonumber\\
T I_1(s)&=-\frac{Ts}{4\pi}
\left[1+\epsilon(2+2\ell_s)+\order(\epsilon^2)\right],
\end{align}
where $\ell_h=\ln[\overline M/(4\pi T)]$, $\ell_s=\ln[\overline M/(2s)]$ and $\ell_m=\ln(\overline M/m)$. Their square, omitting the term proportional to $s^2$, is
\begin{align}
A_\epsilon^2={}&\frac{T^4}{144}
[1+\epsilon(4+4Z_{-1}+4\ell_h)]\nonumber\\
&-\frac{T^3s}{24\pi}
[1+\epsilon(4+2Z_{-1}+2\ell_h+2\ell_s)]
+\cdots .
\end{align}
Multiplying this expression by the factor in Eq.~\eqref{eq:polepieceHT}, with
\begin{equation}
\left(\frac{\overline M}{m}\right)^{2\epsilon}
\left(\frac1\epsilon+2\right)=\frac1\epsilon+2+2\ell_m+\order(\epsilon),
\end{equation}
gives
\begin{align}
F_\epsilon={}&\frac{T^4}{24(4\pi)^2}
\left[\frac1\epsilon+6+4Z_{-1}+4\ell_h+2\ell_m\right]\nonumber\\
&-\frac{T^3s}{(4\pi)^3}
\left[\frac1\epsilon+6+2Z_{-1}
+2\ell_h+2\ell_s+2\ell_m\right]+\cdots .
\label{eq:FepHT}
\end{align}
The poles match those in Eq.~\eqref{eq:basketHTfull} term by term. The exact decomposition then implies
\begin{equation}
6K_2^{\rm ch}+4K_3^{\rm ch}
=\frac{(4\pi)^6}{T^4}(\bb-F_\epsilon)+\order\!(x^2\ln^2 x)
\label{eq:K2K3matching}
\end{equation}
through the finite Laurent term. The difference in Eq.~\eqref{eq:K2K3matching} merely isolates the remaining finite sectors of the same bare diagram; it does not introduce renormalization counterterms.

Subtracting the hard brackets of Eqs.~\eqref{eq:basketHTfull} and \eqref{eq:FepHT} gives
\begin{align}
&6\ell_h+\frac{91}{15}+8Z_{-1}-2Z_{-3}
-(6+4Z_{-1}+4\ell_h+2\ell_m)\nonumber\\
&=\frac1{15}+4Z_{-1}-2Z_{-3}+2\ln\frac{x}{4\pi}.
\end{align}
For the soft difference, taking $T^3s/(4\pi)^3$ as a positive prefactor, the bracket is
\begin{align}
&6+2Z_{-1}+2\ell_h+2\ell_s+2\ell_m
-(6\ell_s+8-4\ln2)\nonumber\\
&=2\ln x+C_H+4\ln q,\qquad
C_H=2Z_{-1}-2+4\ln2-2\ln\pi .
\end{align}
The scale $\overline M$ cancels from both differences. We have thus
\begin{align}
6K_2^{\rm ch}+4K_3^{\rm ch}
={}&\frac{(4\pi)^4}{24}\left[\frac1{15}
+4Z_{-1}-2Z_{-3}+2\ln\frac{x}{4\pi}\right]\nonumber\\
&+64\pi^3xq[2\ln x+C_H+4\ln q]+\order\!(x^2\ln^2 x).
\label{eq:combinedHT}
\end{align}

Solving for $K_3^{\rm ch}$ and using Eq.~\eqref{eq:K2asymmatched}, the zeroth-order terms combine to
\begin{align}
K_{30}&=\frac{(4\pi)^4}{96}
\left[\frac1{15}+4Z_{-1}-2Z_{-3}
+2\ln\frac{x}{4\pi}\right]\nonumber\\
&\quad-\frac{3}{2}K_{2,\mathrm{lead}}(x)\nonumber\\
&=\frac{(4\pi)^4}{48}\left[-\frac7{15}+Z_{-1}-Z_{-3}\right].
\end{align}
The terms linear in $x$ are obtained from the second line of Eq.~\eqref{eq:combinedHT} and the linear term of $-3K_2^{\rm ch}/2$. They give
\begin{align}
K_3^{\rm ch}-K_{30}
={}&16\pi^3x\left\{q[2\ln x+C_H+4\ln q]\right.\nonumber\\
&\left.\hspace{16mm}+q(\ln x-L_T)+r\arcsin r\right\}+\order\!(x^2\ln(1/x))\nonumber\\
={}&16\pi^3x[3q\ln x+q\mathcal C+4q\ln q
+r\arcsin r]+\order\!(x^2\ln(1/x)),
\label{eq:K3matched}
\end{align}
with $\mathcal C=C_H-L_T$, as in Eq.~\eqref{eq:K3constant}. This establishes Eq.~\eqref{eq:K3chargedhighT}. In the dimensional normalization of Eq.~\eqref{eq:B3}, the three-thermal sector reads
\begin{align}
\bb_3(T,\mu;m)
={}&\frac{T^4}{12(4\pi)^2}\left[-\frac7{15}+Z_{-1}-Z_{-3}\right]\nonumber\\
&+\frac{mT^3}{(4\pi)^3}
\left[3q\ln x+q\mathcal C+4q\ln q+r\arcsin r\right]\nonumber\\
&+\order\!(m^2T^2\ln(T/m)).
\label{eq:B3analyticHT}
\end{align}
At $r=0$, the result reduces to $K_3^{\rm ch}(x,0)=K_{30}+48\pi^3x[\ln x+\mathcal C/3]+\order\!(x^2\ln(1/x))$; it is even in $r$, independent of $\overline M$, and valid at fixed $|r|<1$. A direct numerical check of the original three-thermal integral is given in \appref{app:numbers}.

\subsection{Dilute limit of the thermal integrals}

At $\epsilon=0$, the exact Bessel representation in Eq.~\eqref{eq:J1Besselsum} is
\begin{equation}
J_1^{\rm ch}=8\frac{m}{T}\sum_{n=1}^{\infty}\frac1n
\cosh\!\left(\frac{n\mu}{T}\right)K_1\!\left(\frac{nm}{T}\right).
\label{eq:J1lowTBesselsum}
\end{equation}
For $m/T\gg1$, the modified Bessel function satisfies
\begin{equation}
K_1(z)=\sqrt{\frac{\pi}{2z}}\,\ee^{-z}
\left[1+\frac{3}{8z}-\frac{15}{128z^2}+\order(z^{-3})\right].
\label{eq:K1largez}
\end{equation}
The sum in Eq.~\eqref{eq:J1lowTBesselsum} is then dominated by $n=1$, and therefore
\begin{align}
J_1^{\rm ch}\big|_{\epsilon=0}=&
2\sqrt{\frac{2\pi m}{T}}
\left[\ee^{-(m-\mu)/T}+\ee^{-(m+\mu)/T}\right]
\nonumber\\
&\times\left[1+\frac{3T}{8m}-\frac{15T^2}{128m^2}
+\order\!\left(\frac{T^3}{m^3}\right)\right]
+\order\!\left(\sqrt{\frac{m}{T}}\,\ee^{-2(m-|\mu|)/T}\right).
\label{eq:J1lowT}
\end{align}
Equivalently, the leading term can be written as
\begin{align}
J_1^{\rm ch}\big|_{\epsilon=0}
={}&4\sqrt{\frac{2\pi m}{T}}\,\ee^{-m/T}\cosh\!\left(\frac{\mu}{T}\right)
\left[1+\frac{3T}{8m}+\order\!\left(\frac{T^2}{m^2}\right)\right]\nonumber\\
&+\order\!\left(\sqrt{\frac{m}{T}}\,\ee^{-2(m-|\mu|)/T}\right).
\label{eq:J1lowTcosh}
\end{align}
For fixed nonzero $\mu$ the least suppressed exponential is $\exp[-(m-|\mu|)/T]$.

Because $J_1^{\rm ch}$ multiplies ultraviolet poles in Eqs.~\eqref{eq:B1} and~\eqref{eq:B2}, it is useful to retain the dimensional-regularization parameter in its leading low-temperature term.  Starting directly from Eq.~\eqref{eq:J1eps}, inserting Eqs.~\eqref{eq:lowTNRenergy} and~\eqref{eq:lowTBose}, and using
\begin{equation}
\int_0^\infty\!\dd k\,k^{2-2\epsilon}
\exp\!\left(-\frac{k^2}{2mT}\right)
=\frac12(2mT)^{3/2-\epsilon}\Gamma\!\left(\frac32-\epsilon\right),
\label{eq:lowTGaussianJ1}
\end{equation}
gives
\begin{align}
J_1^{\rm ch}=&
2^{3/2-\epsilon}\sqrt{\pi}\,\ee^{\gamma_E\epsilon}
\left(\frac{m}{T}\right)^{1/2+\epsilon}
\left[\ee^{-(m-\mu)/T}+\ee^{-(m+\mu)/T}\right]
\left[1+\order\!\left(\frac{T}{m}\right)\right].
\label{eq:J1lowTeps}
\end{align}
The relative power remainder is stated at fixed $\epsilon$ near zero, before the Laurent expansion; higher windings have been absorbed into it at fixed $|\mu|/m<1$. Expanding the regulated factors can additionally generate logarithms of $m/T$ in the Laurent coefficients. Substitution into Eq.~\eqref{eq:B1} yields the leading one-thermal contribution,
\begin{align}
\bb_1=&\frac{4m^2T^2}{(4\pi)^6}
\left(\frac{\overline M}{m}\right)^{6\epsilon}
\left[-\frac{3}{2\epsilon^2}-\frac{17}{4\epsilon}+C_1\right]
2^{3/2-\epsilon}\sqrt{\pi}\,\ee^{\gamma_E\epsilon}
\left(\frac{m}{T}\right)^{1/2+\epsilon}
\nonumber\\
&\times\left[\ee^{-(m-\mu)/T}+\ee^{-(m+\mu)/T}\right]
\left[1+\order\!\left(\frac{T}{m}\right)\right].
\label{eq:B1lowT}
\end{align}
At fixed nonzero $\mu$, the leading three-dimensional thermal factor in $\bb_1$ is proportional to $m^{5/2}T^{3/2}\exp[-(m-|\mu|)/T]$.

We next expand the exact kernel in Eq.~\eqref{eq:K2cd}.  In the dominant nonrelativistic region $k_1,k_2\sim\sqrt{mT}$, consider first the on-shell sign choices $\sigma=-\tau$.  Then
\begin{equation}
\sigma E_1+\tau E_2=\order(T),
\qquad
\kappa=\order(\sqrt{mT}),
\label{eq:K2lowToppositesigns}
\end{equation}
and the third branch of the kernel in Eq.~\eqref{eq:f2} gives
\begin{equation}
f_2(\sigma E_1+\tau E_2,\kappa)
=2+\order\!\left(\frac{T}{m}\right).
\label{eq:f2lowTopposite}
\end{equation}
The angular integration already encoded in $\kappa$ is then
\begin{equation}
\int_{|k_1-k_2|}^{k_1+k_2}\!\dd\kappa\,\kappa\,
 f_2(\sigma E_1+\tau E_2,\kappa)
=4k_1k_2\left[1+\order\!\left(\frac{T}{m}\right)\right].
\label{eq:K2lowTkappaint}
\end{equation}
For the equal-sign choices $\sigma=\tau$, the invariant is close to the two-particle threshold.  Indeed,
\begin{equation}
( E_1+E_2)^2-\kappa^2-4m^2
=|\mathbf k_1-\mathbf k_2|^2+\order\!\left(\frac{k_i^4}{m^2}\right),
\label{eq:K2lowTthreshold}
\end{equation}
so Eq.~\eqref{eq:f2} starts one power of $T/m$ below Eq.~\eqref{eq:f2lowTopposite}.  The opposite-sign part therefore fixes the leading power of the charge-averaged kernel $K_2^{\rm ch}$.

The radial integral required in Eq.~\eqref{eq:K2lowTkappaint} is
\begin{align}
\int_0^\infty\!\dd k\,\frac{k^2}{E}\,\ee^{-E/T}
=&\frac{\ee^{-m/T}}{m}
\int_0^\infty\!\dd k\,k^2\ee^{-k^2/(2mT)}
\left[1+\order\!\left(\frac{T}{m}\right)\right]
\nonumber\\
=&\sqrt{\frac{\pi}{2}}\,m^{1/2}T^{3/2}\ee^{-m/T}
\left[1+\order\!\left(\frac{T}{m}\right)\right].
\label{eq:K2lowTradial}
\end{align}
For a fixed charge pair $(c,d)$, the two opposite-sign choices carry the chemical weights
\begin{equation}
\ee^{-2m/T}\left[\ee^{(c-d)\mu/T}+\ee^{-(c-d)\mu/T}\right]
=2\ee^{-2m/T}\cosh\left[(c-d)\frac{\mu}{T}\right].
\label{eq:K2lowTchargeweight}
\end{equation}
Using Eqs.~\eqref{eq:K2cd}, \eqref{eq:K2lowTkappaint}, and~\eqref{eq:K2lowTradial}, the opposite-sign contribution for that pair is
\begin{equation}
K_2^{cd}\big|_{\sigma=-\tau}
=-32\pi\frac{m}{T}\ee^{-2m/T}
\cosh\!\left[(c-d)\frac{\mu}{T}\right]
\left[1+\order\!\left(\frac{T}{m}\right)\right].
\label{eq:K2cdlowTopposite}
\end{equation}

The pole part in Eq.~\eqref{eq:B2} follows from Eq.~\eqref{eq:J1lowTeps}.  Thus, the leading two-thermal sector can be kept in a form that is consistent with dimensional regularization,
\begin{align}
\bb_2=&\frac{6T^4}{(4\pi)^6}
\left(\frac{\overline M}{m}\right)^{6\epsilon}
\Bigg\{\left(\frac1\epsilon+2\right)
2^{3-2\epsilon}\pi\,\ee^{2\gamma_E\epsilon}
\left(\frac{m}{T}\right)^{1+2\epsilon}
\left[\ee^{-(m-\mu)/T}+\ee^{-(m+\mu)/T}\right]^2
\nonumber\\
&\qquad\times\left[1+\order\!\left(\frac{T}{m}\right)\right]
\nonumber\\
&\hspace{1.5cm}
-\frac{32\pi}{3}\frac{m}{T}\ee^{-2m/T}
\left[1+2\cosh\!\left(\frac{2\mu}{T}\right)\right]
\nonumber\\
&\qquad+\order\!\left(\ee^{-2(m-|\mu|)/T}\right)\Bigg\}.
\label{eq:B2lowT}
\end{align}
As in Eq.~\eqref{eq:J1lowTeps}, the relative remainder multiplying the pole term is taken before expansion in $\epsilon$, whereas the last remainder refers to the finite kernel at $\epsilon=0$. Both absorb the higher windings at fixed $|\mu|/m<1$.

For the three-line contribution, choose the representative sign assignment $(\sigma,\tau,\upsilon)=(+,+,-)$.  Equation~\eqref{eq:E3cut} gives
\begin{align}
&(E_1+E_2-E_3)^2-|\mathbf k_1+\mathbf k_2+\mathbf k_3|^2-m^2
\nonumber\\
&\qquad=-2\left[k_3^2+\mathbf k_1\!\cdot\!\mathbf k_2
+\mathbf k_1\!\cdot\!\mathbf k_3+\mathbf k_2\!\cdot\!\mathbf k_3\right]
+\order\!\left(\frac{k_i^4}{m^2}\right).
\label{eq:K3lowTdenominator}
\end{align}
The quadratic form is diagonalized by the explicitly orthogonal change of variables
\begin{equation}
\mathbf u=\frac{\mathbf k_1+\mathbf k_2+2\mathbf k_3}{\sqrt6},
\qquad
\mathbf v=\frac{-\mathbf k_1+\mathbf k_2}{\sqrt2},
\qquad
\mathbf w=\frac{-\mathbf k_1-\mathbf k_2+\mathbf k_3}{\sqrt3}.
\label{eq:K3lowTorthogonal}
\end{equation}
It preserves both the integration measure and the Gaussian,
\begin{equation}
k_1^2+k_2^2+k_3^2=u^2+v^2+w^2,
\label{eq:K3lowTGaussiannorm}
\end{equation}
and the leading nonrelativistic principal-value denominator in Eq.~\eqref{eq:K3lowTdenominator} is
\begin{equation}
\mathcal P\frac{1}{3u^2-v^2}.
\label{eq:K3lowTPVdiag}
\end{equation}
To control the error after integration, rather than expanding at the pole itself, for this kinematic argument set $p_1=(E_1,\mathbf k_1)$, $p_2=(E_2,\mathbf k_2)$, and $p_3=(E_3,-\mathbf k_3)$, with Minkowski scalar products used only for these on-shell kinematic invariants. In the rest frame of the pair $p_1+p_2$, let $p$ be the magnitude of either pair momentum and $l$ the magnitude of the third momentum. The exact invariant is
\[
(p_1+p_2-p_3)^2-m^2
=4\sqrt{m^2+p^2}\big(\sqrt{m^2+p^2}-\sqrt{m^2+l^2}\big).
\]
Rationalizing the difference fixes the principal-value pole exactly at $l^2=p^2$, with a smooth prefactor. The on-shell measures and the Boltzmann weights in these variables have relative corrections of order $T/m$ after rescaling the momenta by $\sqrt{mT}$. The radial principal-value integral can be expanded after subtracting its smooth numerator at $l=p$ (the principal value of $\int_0^\infty \dd l/(l^2-p^2)$ vanishes for $p>0$). This yields a relative $\order(T/m)$ correction to the integrated enhanced term. The two all-equal energy-sign assignments lack the $1/(mT)$ enhancement and are also down by $T/m$ at the smallest Boltzmann exponent.
 
The leading Gaussian integral generated by the three Boltzmann factors is therefore
\begin{align}
&\int\!\dd^3u\,\dd^3v\,\dd^3w\,
\ee^{-(u^2+v^2+w^2)/(2mT)}
\mathcal P\frac{1}{3u^2-v^2}
\nonumber\\
&=(2\pi mT)^{3/2}\,64\pi^2(mT)^2
\mathcal P\int_0^\infty\!\dd t\,
\frac{t^2}{2(1+t^2)^2(3-t^2)}.
\label{eq:K3lowTGaussianPV}
\end{align}
To evaluate the remaining principal-value integral, we use
\begin{equation}
\frac{t^2}{2(1+t^2)^2(3-t^2)}
=\frac{3}{32(1+t^2)}-\frac{1}{8(1+t^2)^2}-\frac{3}{32(t^2-3)}.
\label{eq:K3lowTPVdecomp}
\end{equation}
Since
\begin{equation}
\mathcal P\int_0^\infty\frac{\dd t}{t^2-3}=0,
\qquad
\int_0^\infty\frac{\dd t}{1+t^2}=\frac\pi2,
\qquad
\int_0^\infty\frac{\dd t}{(1+t^2)^2}=\frac\pi4,
\label{eq:K3lowTPVelementary}
\end{equation}
we obtain
\begin{equation}
\mathcal P\int_0^\infty\!\dd t\,
\frac{t^2}{2(1+t^2)^2(3-t^2)}=\frac{\pi}{64}
\label{eq:K3lowTPVresult}
\end{equation}
and hence
\begin{align}
&\int\!\dd^3k_1\dd^3k_2\dd^3k_3\,
\ee^{-(k_1^2+k_2^2+k_3^2)/(2mT)}
\mathcal P\frac{-1}{(E_1+E_2-E_3)^2-\kappa^2-m^2}
\nonumber\\
&\qquad=2^{3/2}\pi^{9/2}(mT)^{7/2}
\left[1+\order\!\left(\frac{T}{m}\right)\right].
\label{eq:K3lowTGaussianfinal}
\end{align}

\section{Renormalization of the thermal pressure}
\label{app:pressure}

To obtain the thermal pressure in Sec.~\ref{sec:pressure}, the vacuum subtraction and mass renormalization must be performed consistently through order $\lambda^2$. We start from the connected vacuum diagrams in terms of canonically normalized bare fields so that the cancellation of the poles can be followed explicitly. The conserved charge fixes the chemical-potential shift in the kinetic term. A constant field normalization contributes only to the vacuum normalization of the partition function. Define $I=\sumint_K D_+(K)$ and $J=-\partial I/\partial m^2=\sumint_K D_+(K)^2$, using $D_+(-K)=D_-(K)$. Write $I=I_v+A_\epsilon$ and $J=J_v+J_{{\rm th},\epsilon}$; the subscript $v$ denotes the corresponding vacuum integral and the thermal parts are retained at finite $\epsilon$ until the poles cancel.

In the measure of Eq.~\eqref{eq:sumint}, the grand potential before subtraction is
\begin{equation}
\mathcal F=\mathcal F_0(m_0^2)
+\frac{\lambda_0}{3}I(m_0^2)^2
-\lambda_0^2\left[\frac{2}{9}I(m_0^2)^2J(m_0^2)
+\frac{1}{18}\bb(m_0^2)\right]+\mathcal E_0+\order(\lambda_0^3).
\label{eq:pressurebare}
\end{equation}
Here $\partial\mathcal F_0/\partial m_0^2=I$, and $\lambda_0$ denotes the dimensionless bare coupling (the coupling in the canonical action is $\lambda_0\left(\frac{\ee^{\gamma_E}\overline M^2}{4\pi}\right)^\epsilon$). As in Eq.~\eqref{eq:master}, the dimensional factors from the vertices and the normalization of $\mathcal F$ are absorbed into the loop measures. At two vertices, the remaining expansion coefficient is $-(\lambda_0/6)^2/2$. There are $16$ contractions with one local pair at each vertex and four contractions with all lines joining the vertices. The two lines joining the tadpoles give $J$ after reversing one momentum. Subtracting $\mathcal F(0,0)$ at the same bare parameters removes the vacuum-energy counterterm $\mathcal E_0$ and the vacuum basketball.

To exhibit the remaining cancellations, write $m_0^2=m^2+\lambda d_1+\lambda^2 d_2$ and $\lambda_0=\lambda+\lambda^2 c$ through second order in $\lambda$. In our convention the one-loop $O(2)$ coupling counterterm and the vacuum pole-mass conditions are
\begin{equation}
c=\frac{5}{3(4\pi)^2\epsilon},\qquad
d_1=-\frac{2}{3}I_v,\qquad
d_2=\frac{2}{9}I_{\rm sun}(-m^2)-\frac{2}{3}c I_v .
\label{eq:polemasschoice}
\end{equation}
The first mass shift cancels the vacuum tadpole self-energy. At the next order its insertion in that tadpole cancels the diagram with a vacuum tadpole inserted on the internal line. The remaining on-shell self-energy is the sunset with coefficient $-2\lambda^2/9$ and the tadpole with the coupling counterterm. This gives $d_2$ in Eq.~\eqref{eq:polemasschoice}. The sunset integral, including its finite term, is given in Eq.~\eqref{eq:sunset}.

The second derivative of $\mathcal F_0$, the mass insertion in the figure-eight, and the three-loop graph with two tadpoles combine into $-J(d_1+2I/3)^2/2=-2JA_\epsilon^2/9$ at order $\lambda^2$. The coefficient linear in $A_\epsilon$ is
$d_2+2cI_v/3-2I_{\rm sun}(-m^2)/9=0$; the last term comes from the basketball with one thermal line. Thus the vacuum-subtracted grand potential through this order is
\begin{align}
\mathcal F(T,\mu)-\mathcal F(0,0)
=&-P_0+\frac{\lambda}{3}A^2\nonumber\\
&+\lambda^2\lim_{\epsilon\to0}
\left[\frac{c}{3}A_\epsilon^2-\frac{2}{9}(J_v+J_{{\rm th},\epsilon})A_\epsilon^2
-\frac{\bb_2+\bb_3}{18}\right]+\order(\lambda^3).
\end{align}
With $L=\ln(\overline M^2/m^2)$, the vacuum integral is $J_v=(1/\epsilon+L)/(4\pi)^2+\order(\epsilon)$. The momentum-independent term of $\bb_2/18$ is $A_\epsilon^2(1/\epsilon+L+2)/[3(4\pi)^2]$ through finite order. The residue proportional to $A_\epsilon^2/(4\pi)^2$ is consequently $5/9-2/9-1/3=0$. The common regulated thermal factor cancels before the limit is taken. The finite pieces of $\bb_2$ and $\bb_3$, together with $J_{{\rm th},\epsilon}\to J_{\rm th}$, then give Eq.~\eqref{eq:physicalpressure} after reversing the sign to obtain the pressure.

\makeatletter
\let\auto@bib@innerbib\@empty
\makeatother

\end{document}